\documentclass[aip,jmp,amsmath,amssymb,preprint,]{revtex4-2}
\usepackage{graphicx}
\usepackage{dcolumn}
\usepackage{bm}
\usepackage[utf8]{inputenc}
\usepackage[T1]{fontenc}
\usepackage{mathptmx}
\usepackage{etoolbox}
\usepackage{xcolor}
\usepackage{float}
\usepackage[uncertainty-mode=separate]{siunitx}

\newcommand{\tabcell}[2]{\parbox[t]{#1}{\raggedright #2\strut}}

\newcommand{\obsfrac}{\varphi}
\newcommand{\dyson}{\beta}
\newcommand{\absorb}{\gamma}
\newcommand{\xiTRI}{\xi}
\newcommand{\Ltot}{\mathcal{L}}
\newcommand{\avg}[1]{\left\langle #1 \right\rangle}
\newcommand{\Nbar}{\bar N}

\newcommand{\Smat}{\hat S}
\newcommand{\Kmat}{\hat K}
\newcommand{\dd}{\mathrm{d}}
\newcommand{\ee}{\mathrm{e}}
\newcommand{\ii}{\mathrm{i}}
\newcommand{\erf}{\operatorname{erf}}
\newcommand{\cableloss}{\eta}
\usepackage[normalem]{ulem}

\begin{document}

\title{Microwave networks from random-matrix statistics to isoscattering non-isospectral graphs}

\author{Afshin~Akhshani}
\author{Omer~Farooq}
\author{Ma{\l}gorzata~Bia{\l}ous}
\author{Szymon~Bauch}
\author{Micha{\l}~{\L}awniczak}
\author{Leszek~Sirko}
\affiliation{Institute of Physics, Polish Academy of Sciences, Aleja Lotnik\'ow 32/46, 02-668 Warsaw, Poland}

\date{\today}

\begin{abstract}
	Quantum graphs, consisting of one-dimensional edges coupled at vertices, are physical and mathematical models whose spectra are determined by secular equations. They provide a versatile framework for investigating quantum chaos and chaotic scattering. The seminal paper establishing the foundations of quantum chaos on graphs was published by Kottos and Smilansky (Tsampikos Kottos and Uzy Smilansky, Physical Review Letters 79, 4794 (1997)).
	Microwave networks have subsequently been proposed as experimental wave simulators of quantum graphs, providing an effective platform for studying their spectral and scattering properties. Here, we review the major achievements of the experimental research program developed by the group of Leszek Sirko, highlighting its contributions to the study of  wave and quantum chaos, and chaotic scattering.
	
\end{abstract}

\maketitle

\section{Introduction}\label{sec:intro}

Graphs have a long history in chemistry, mathematics and physics. Pauling modeled the electrons of aromatic molecules as moving along the bonds,~\cite{Pauling1936JCP} Ruedenberg and Scherr developed this into a free-electron network model of conjugated molecules,~\cite{Ruedenberg1953JCP} and Roth obtained the first trace formula for the Laplacian on a metric graph;~\cite{Roth1983CRAS} the spectral theory of networks and of quantum motion on branching graphs followed.~\cite{vonBelow1985LAA,Exner1989RMP} Kottos and Smilansky introduced quantum graphs as models of quantum chaos: they showed numerically that graphs with incommensurate edge lengths have random-matrix statistics, derived an exact trace formula over periodic orbits and extended the model to chaotic scattering.~\cite{Kottos1997PRL,Kottos1999AnnPhys,Kottos2000PRL,Kottos2003JPA} Kostrykin and Schrader characterized the self-adjoint vertex conditions and the vertex scattering matrices,~\cite{Kostrykin1999JPA} and surveys and monographs cover the field.~\cite{Kuchment2004WRM,Gnutzmann2006AdvPhys,Berkolaiko2013book,Kurasov2024book}

Bohigas, Giannoni and Schmit conjectured that the spectral fluctuations of quantum systems with chaotic classical limits are those of random matrices of the same symmetry.~\cite{Bohigas1984PRL,Haake2018} Gnutzmann and Altland proved that individual time-reversal-invariant graphs have Gaussian ortogonal ensemble (GOE) spectral correlations in the limit of many bonds, for simple graphs with rationally independent, moderately varying lengths whose classical dynamics has a spectral gap that closes slowly enough as the number of bonds grows,~\cite{GnutzmannAltland2004PRL} and Pluha{\v{r}} and Weidenm\"uller proved, for mixing time-reversal-invariant graphs, that spectral and scattering correlation functions coincide with those of the GOE in the limit of infinitely many bonds.~\cite{Pluhar2014PRL} These results are asymptotic: a finite graph has a finite number of bonds, and back-scattering at its vertices produces orbits confined to single bonds; the results reviewed below show exactly such non-universal effects.~\cite{Dietz2017PRE,Hul2011PRE}

Hul \textit{et al.}\ were the first to simulate quantum graphs experimentally: they showed that networks of coaxial cables obey the equations of quantum graphs and that their measured resonances agree with the computed eigenvalues.~\cite{Hul2004PRE} A laboratory graph (microwave network) has an exact model in the form of a secular equation, which takes into account the measured lengths of the edges and the properties of the vertices. This enables experiments and numerical simulations to be compared resonance by resonance, if necessary (Sec.~\ref{sec:measurement}).

 This review covers over two decades of work on microwave and quantum graphs by a single research program. Earlier reviews treat the theory of graphs as models of quantum chaos~\cite{Kottos1999AnnPhys,Gnutzmann2006AdvPhys} and their mathematics;~\cite{Berkolaiko2013book,Kurasov2024book} and our earlier reports describe the simulation of graphs by microwave networks.~\cite{Lawniczak2011CMSIM,Lawniczak2016Handbook} Results of other groups that use microwave graphs~\cite{Rehemanjiang2016PRL,Che2025PRE,Dietz2024PRE,Lu2024arXiv,Chen2022PRE,Chen2021PRL,Chen2020,Ghutishvili2023} are compared where they address the same issues.

Section~\ref{sec:theory} gives the theory: quantum graphs, symmetries and random-matrix ensembles, the analysis of spectral statistics and the statistics of scattering matrices. Section~\ref{sec:platform} describes the microwave networks, the construction of the symmetry classes and the measurement.  A statistical program tests random-matrix predictions for the spectra (Sec.~\ref{sec:spectral}) and the scattering matrices (Sec.~\ref{sec:scattering}) of ensembles of networks. A deterministic program uses the spectrum or scattering matrix of one specific graph to recover its properties (Sec.~\ref{sec:shape}) and studies the resonances of open graphs (Sec.~\ref{sec:open}) and graph-based devices (Sec.~\ref{sec:devices}). The coupling to the leads links the two. Section~\ref{sec:summary} gives a summary and a research program. Throughout, the text distinguishes measured, computed and theoretical results; equation, figure and table numbers are given where a specific result of a cited paper is used; and uncertainties are quoted as in the cited papers, with their meaning (fit uncertainty or sample standard deviation) where the paper states it.

\section{Theoretical essentials}\label{sec:theory}

\subsection{Quantum graphs: closed and open}\label{sec:qg}
A metric graph consists of vertices joined by edges of lengths $l_e$, with total length $\Ltot$; a quantum graph~\cite{Kottos1999AnnPhys,Gnutzmann2006AdvPhys,Berkolaiko2013book} is a metric graph equipped with the operator $-\dd^2/\dd x^2$ on each edge and boundary conditions at the vertices (vertex conditions), so that each edge carries $-u_e''=k^2u_e$. Self-adjoint vertex conditions can be written as $A\Psi+B\Psi'=0$, with $\Psi$ and $\Psi'$ the values and outgoing derivatives of the functions on the edges meeting at the vertex, and the vertex scattering matrix is $\sigma(k)=-(A+\ii kB)^{-1}(A-\ii kB)$. Standard (Neumann or Kirchhoff) conditions impose continuity and a vanishing sum of outgoing derivatives. They give the $k$-independent matrix $\sigma_{ee'}=2/d-\delta_{ee'}$ at a vertex of degree $d$, so that a wave is back-scattered with amplitude $2/d-1$ and transmitted into each other edge with amplitude $2/d$;~\cite{Kottos1999AnnPhys,Gnutzmann2006AdvPhys} back-scattering therefore dominates at vertices of large degree [Eq.~(11) of Ref.~\onlinecite{Hul2011PRE}]. Dirichlet conditions: $\Psi=0$, give reflection with amplitude $-1$. Some of the numerical studies reviewed here also replace the Neumann matrices by fixed random matrices drawn from Dyson's circular orthogonal ensemble (COE, Sec.~\ref{sec:symmetries}), whose elements are random in phase and magnitude, so that back-scattering is no longer singled out. Such graphs with COE vertex matrices are computed from the bond scattering matrix below [Sec.~II of Ref.~\onlinecite{Hul2011PRE}]; since a COE matrix is unitary and symmetric but in general not Hermitian, they are unitary quantum maps rather than graphs with self-adjoint vertex conditions (Sec.~\ref{sec:engineering}).

Waves propagating along the $2|E|$ directed bonds and scattered at the vertices define the unitary bond scattering matrix~\cite{Kottos1997PRL,Kottos1999AnnPhys} $\mathcal U(k)=\Sigma\,D(k)$, where $\Sigma$ collects the vertex scattering amplitudes and $D(k)=\mathrm{diag}(\ee^{\ii kl_b})$; the eigenvalues of the closed graph are the solutions of the secular equation $\det[I-\mathcal U(k)]=0$. For $k$-independent vertex scattering matrices the smooth part of the counting function is given by Weyl's law,
\begin{equation}
	\Nbar(k)=\Ltot k/\pi+\Nbar_0 ,
	\label{eq:weyl}
\end{equation}
where $\Ltot$ is the total optical length of the graph and the constant $\Nbar_0$ depends on the graph and its vertex conditions.~\cite{Gnutzmann2006AdvPhys} The fluctuating part is given exactly by a sum over periodic orbits whose amplitudes are products of vertex scattering amplitudes, the trace formula of Roth and of Kottos and Smilansky~\cite{Roth1983CRAS,Kottos1997PRL,Kottos1999AnnPhys} [Eqs.~(6)--(8) of Ref.~\onlinecite{Dietz2017PRE}]. Attaching semi-infinite leads to some vertices, the contact vertices, makes the graph open.\cite{Kottos2000PRL,Kottos2003JPA} Its scattering matrix $\Smat(k)$ is unitary for real $k$ when there are no losses. Four sets of numbers must then be distinguished:
\begin{enumerate}
	\item[(i)] the eigenvalues $\lambda_n=k_n^2$ of the dissipation-less closed graph, the graph without leads, which are real, with $k_n$ the roots of the secular equation;
	\item[(ii)] the resonances of the open graph, complex wave numbers $k$ with $\mathrm{Im}\,k<0$ at which $\Smat(k)$, continued to complex $k$, has poles; without losses the resonance width, $-2\,\mathrm{Im}\,k$, is due to escape into the leads;
	\item[(iii)] eigenvalues of the closed graph whose eigenfunctions satisfy both Dirichlet and standard conditions at every contact vertex, so that they never reach the leads; they remain real eigenvalues of the open graph, embedded in the continuum, but do not appear in $\Smat$ and are called invisible (Secs.~\ref{sec:invisible} and~\ref{sec:topres});\cite{Farooq2025SR}
	\item[(iv)] the resonance frequencies and widths obtained from the measured $\Smat$, for example from the minima of $|S_{aa}|$ or $|\det\Smat|$, which estimate (ii) shifted and broadened by absorption.
\end{enumerate}
The continued resolvent of the open graph has poles exactly at (ii) and (iii) [p.~1 of Ref.~\onlinecite{Lawniczak2019PRL}]. Embedded eigenvalues arise on loops whose edge lengths are rationally related, including a single edge closed into a loop of length $l$, which carries $\sin(2\pi mx/l)$ for any $l$;\cite{Exner2010JPA} the experiments avoid them by choosing incommensurate edge lengths [p.~1 of Ref.~\onlinecite{Lawniczak2019PRL}]. Absorption in the cables enters as $k\to k+\ii\cableloss\sqrt{k}$.\cite{Hul2004PRE} Spectral experiments use the measured resonance positions (iv) in place of the eigenvalues (i), which only calculations give. This is justified, to within about a resonance width, only for isolated resonances, whose widths, of order $(\Delta/2\pi)(\sum_aT_a+\absorb_{\mathrm{abs}})$ (Sec.~\ref{sec:scatstat}),\cite{Lawniczak2020PREb} are small compared with the mean spacing $\Delta$, that is, for few leads and weak absorption. It fails at balanced vertices (Sec.~\ref{sec:nonweyl}), and the invisible eigenvalues (iii) are seen only when a perturbation turns them into resonances (Secs.~\ref{sec:invisible} and~\ref{sec:topres}).

\subsection{Symmetries and random-matrix ensembles}\label{sec:symmetries}
Three properties have to be kept apart. Time-reversal invariance (TRI) is an antiunitary symmetry $\hat T=\hat U C$ of the wave equation, with $\hat U$ unitary and $C$ complex conjugation; for spinless waves $\hat T=C$ and $\hat T^2=1$ (Ref.~\onlinecite{Lawniczak2023PRE}). Reciprocity is the symmetry $\Smat=\Smat^{\mathrm T}$ of the scattering matrix; it follows from TRI with $\hat T=C$ and is tested directly by comparing $S_{ab}$ with $S_{ba}$.~\cite{Dietz2009PRL} A system can be TRI and still have statistics of another class, for instance when a geometric symmetry splits the spectrum into sectors without TRI;~\cite{Leyvraz1996JPA,Akila2015JPA} Sec.~\ref{sec:engineering} gives network examples.

Random-matrix ensembles are probability measures on spaces of matrices. The Dyson class identifies the random-matrix ensemble whose statistics a spectrum follows.~\cite{Dyson1962JMP,Haake2018} Dyson's threefold way gives three Gaussian ensembles:~\cite{Dyson1962JMP,Mehta2004book} the Gaussian orthogonal ensemble (GOE, Dyson index $\dyson=1$) for TRI systems with $\hat T^2=1$, the Gaussian unitary ensemble (GUE, $\dyson=2$) for systems without TRI, and the Gaussian symplectic ensemble (GSE, $\dyson=4$) for TRI systems with $\hat T^2=-1$, for which every level is twofold degenerate (Kramers doublets) and each doublet is counted once.~\cite{Haake2018} Unitary operators, such as the bond scattering matrix $\mathcal U(k)$ of Sec.~\ref{sec:qg}, are compared with Dyson's circular ensembles, the COE, CUE and CSE, whose local spectral correlations coincide with those of the GOE, GUE and GSE for large matrices.~\cite{Kottos1999AnnPhys,Mehta2004book,Haake2018}

TRI is either present or broken, but when it is broken weakly the spectral statistics interpolate between those of the GOE and the GUE; Refs.~\onlinecite{Yunko2020PRE} and~\onlinecite{Bialous2024PRE} call such systems partially TRI violating, and we speak of weak TRI breaking. For large matrices the crossover is described by the Gaussian ensemble of Pandey and Mehta, which interpolates between the GOE and the GUE.~\cite{Pandey1983CMP} The experimental papers describe the nearest-neighbor spacing distribution (NNSD) (Sec.~\ref{sec:analysis}) by an expression based on the $2\times2$ random-matrix model of Lenz and \.Zyczkowski,~\cite{Lenz1992JPA} a surmise for the crossover analogous to the Wigner surmises [Eq.~(3) of Ref.~\onlinecite{Yunko2020PRE}],
\begin{equation}
	P(s,\xiTRI)=\sqrt{\frac{2+\xiTRI^2}{2}}\;s\,c^2(\xiTRI)\,\erf\!\left(\frac{s\,c(\xiTRI)}{\xiTRI}\right)\ee^{-s^2c^2(\xiTRI)/2},
	\label{eq:crossover}
\end{equation}
with $c(\xiTRI)=\sqrt{\pi(2+\xiTRI^2)/4}\,\{1-(2/\pi)[\tan^{-1}(\xiTRI/\sqrt2)-\sqrt2\,\xiTRI/(2+\xiTRI^2)]\}$, which, as we verified, gives unit norm and mean for every $\xiTRI$ and the GOE and GUE surmises for $\xiTRI=0$ and $\xiTRI\to\infty$. In the experiments, $\xiTRI$ is a parameter fitted to the measured NNSD, a measure of the crossover in the statistics rather than the strength of the TRI breaking.

Uncorrelated levels, as in integrable systems, have Poisson statistics,~\cite{BerryTabor1977PRSA} $P(s)=\ee^{-s}$ [Eq.~(5) of Ref.~\onlinecite{Akhshani2023PRE}]. For systems whose phase space consists of statistically independent regular and GOE parts, with relative weights $\rho_1$ and $\rho_2=1-\rho_1$, Berry and Robnik derived intermediate statistics;~\cite{BerryRobnik1984JPA} with the Wigner surmise for the chaotic part they read [Eq.~(7) of Ref.~\onlinecite{Akhshani2023PRE}]
\begin{equation}
	P^{\mathrm{BR}}(s,\rho_1)=\rho_1^2\ee^{-\rho_1 s}\,\mathrm{erfc}\!\left(\tfrac12\sqrt\pi\rho_2 s\right)+\left(2\rho_1\rho_2+\tfrac12\pi\rho_2^3 s\right)\exp\!\left(-\rho_1 s-\tfrac14\pi\rho_2^2s^2\right),
	\label{eq:BR}
\end{equation}
which interpolates between the Poisson ($\rho_1=1$) and the GOE ($\rho_1=0$) distributions, and the corresponding spectral rigidity is $\Delta_3^{\mathrm{BR}}(L,\rho_1)=\Delta_3^{\mathrm{Poisson}}(\rho_1L)+\Delta_3^{\mathrm{GOE}}(\rho_2L)$ [Eq.~(9) of Ref.~\onlinecite{Akhshani2023PRE}]. Spectra with level repulsion at small spacings but an exponential tail, as in pseudo-integrable systems, are described by the semi-Poisson distribution,~\cite{Bogomolny1999PRE} $P(s)=4s\,\ee^{-2s}$.
\subsection{Spectral statistics analysis}\label{sec:analysis}
\subsubsection{Spectral statistics and unfolding}
Spectral statistics are the statistical properties of a sequence of levels: of the eigenvalues of a closed graph or, in an experiment, of the resonance frequencies of an open network. They are analyzed after unfolding, which maps the levels onto a sequence with unit mean spacing. For graphs Weyl's law, Eq.~\eqref{eq:weyl}, provides a parameter-free leading smooth term for the ideal graph, so the levels are unfolded as $\epsilon_i=2\Ltot\nu_i/c$, with $\Ltot$ the total optical length [Eq.~(4) of Ref.~\onlinecite{Akhshani2023PRE}];~\cite{Dietz2017PRE} the constant $\Nbar_0$ shifts all levels equally and does not affect the measures below, whereas the frequency dependence of real components and of the coupling to the leads is neglected. Where doublets are not resolved, one level per doublet is counted and half the total optical length is used: for the Kramers doublets of the symplectic network [p.~4 of Ref.~\onlinecite{Lawniczak2023PRE}] and for the nearly degenerate doublets of the coupled unidirectional network [Sec.~III~A of Ref.~\onlinecite{Farooq2024PRE}]. Short-range measures probe correlations over about one mean spacing, long-range measures over many.

\subsubsection{Short-range measures}
The nearest-neighbor spacing distribution $P(s)$ of the spacings $s_i=\epsilon_{i+1}-\epsilon_i$, or its integral $I(s)=\int_0^s P(s')\,\dd s'$ [Eq.~(6) of Ref.~\onlinecite{Lawniczak2011CMSIM}], is compared with the Wigner surmises
\begin{equation}
	P_{1}(s)=\tfrac{\pi}{2}s\,\ee^{-\pi s^2/4},\quad
	P_{2}(s)=\tfrac{32}{\pi^2}s^2\ee^{-4s^2/\pi},\quad
	P_{4}(s)=\tfrac{2^{18}}{3^6\pi^3}s^4\ee^{-64s^2/(9\pi)},
	\label{eq:surmises}
\end{equation}
which describe the GOE, GUE and GSE ensembles closely.~\cite{Mehta2004book,Haake2018}

\subsubsection{Long-range measures}
The number variance $\Sigma^2(L)=\avg{[n(L)-\avg{n(L)}]^2}$, with $n(L)$ the number of unfolded levels in an interval of length $L$,~\cite{Lawniczak2023PRE} and the spectral rigidity
\begin{equation}
	\Delta_3(L)=\frac1L\avg{\min_{A,B}\int_{-L/2}^{L/2}[N(\epsilon)-A\epsilon-B]^2\dd\epsilon}
	\label{eq:delta3}
\end{equation}
[Eq.~(8) of Ref.~\onlinecite{Akhshani2023PRE}] measure the fluctuations of the counting function $N(\epsilon)$ over $L$ mean spacings. For a sequence of $N$ levels with unit mean spacing, the deviation $\delta_q=\epsilon_{q+1}-\epsilon_1-q$ of the $q$th-neighbor spacing from its mean, $q=0,\dots,N-1$ with $\delta_0=0$, has the discrete Fourier transform
\[
\tilde\delta_m=N^{-1/2}\sum_{q=0}^{N-1}\delta_q\,\ee^{-2\pi\ii mq/N},\qquad S(\tilde k)=|\tilde\delta_m|^2,\quad \tilde k=m/N,
\]
which defines the power spectrum [Eq.~(1) of Ref.~\onlinecite{Bialous2016PRL}; Eq.~(9) of Ref.~\onlinecite{Dietz2017PRE}]. In the asymptotic regime $\tilde k\ll1$, $\avg{S(\tilde k)}\propto\tilde k^{-1}$ for chaotic random-matrix spectra, with or without TRI, the $1/f$ noise of quantum chaos, and $\propto\tilde k^{-2}$ for regular spectra.~\cite{Relano2002PRL,Bialous2016PRL} Finite-$N$ and graph-specific effects modify these power laws separately (Sec.~\ref{sec:goe-networks}).

\subsubsection{Missing levels}\label{sec:missing}
In the experiments levels go missing for three reasons: two resonances closer than their widths cannot be resolved; a resonance whose field vanishes at the contact vertex is too weak to be detected;~\cite{Dietz2017PRE} and nearly degenerate doublets appear as single resonances.~\cite{Farooq2024PRE} Missing levels change both scales. When $n$ adjacent levels are lost, a measured spacing spans $n+1$ true spacings, so the NNSD becomes the weighted sum in Eq.~\eqref{eq:missing-nnsd}: the small-$s$ law $s^{\dyson}$ persists, but the distribution broadens and tends to the Poisson form as $\obsfrac\to0$.\cite{Bohigas2006PRE} For $\obsfrac\approx1$ the NNSD changes little, whereas $\Sigma^2$ and $\Delta_3$ gain terms linear in $L$.\cite{Bohigas2004PLB,Bialous2016PRL} The expressions below model the loss of a fraction $1-\obsfrac$ of the levels, deleted independently and at random from a complete spectrum with the statistics of the parent ensemble.~\cite{Bohigas2004PLB} With $P(n,s)$ the distribution of the spacing to the $(n+1)$st neighbor [Eqs.~(2)--(4) of Ref.~\onlinecite{Bialous2016PRL}],
\begin{gather}
	p(s)=\sum_{n\ge0}(1-\obsfrac)^n P\!\left(n,\tfrac{s}{\obsfrac}\right),\notag\\
	\sigma^2(L)=(1-\obsfrac)L+\obsfrac^2\Sigma^2\!\left(\tfrac{L}{\obsfrac}\right),\quad
	\delta_3(L)=(1-\obsfrac)\tfrac{L}{15}+\obsfrac^2\Delta_3\!\left(\tfrac{L}{\obsfrac}\right),
	\label{eq:missing-nnsd}
\end{gather}
where $P(n,s)\simeq\gamma_n s^{\mu}\ee^{-\varkappa_n s^2}$ with $\mu=1,4$ for $n=0,1$ in the GOE and $\mu=2,7$ in the GUE,~\cite{Bialous2016PRL} and the constants are fixed by $\int_0^\infty P(n,x)\,\dd x=1$ and $\int_0^\infty xP(n,x)\,\dd x=n+1$ for a parent spectrum of unit mean spacing [Eq.~(9) of Ref.~\onlinecite{Farooq2024PRE}]. The power spectrum of an incomplete spectrum is [Eq.~(5) of Ref.~\onlinecite{Bialous2016PRL}]~\cite{Molina2007PLB}
\begin{equation}
	\avg{S(\tilde k)}=\frac{\obsfrac}{4\pi^2}\left(\frac{K(\obsfrac\tilde k)-1}{\tilde k^2}+\frac{K[\obsfrac(1-\tilde k)]-1}{(1-\tilde k)^2}\right)+\frac{1}{4\sin^2(\pi\tilde k)}-\frac{\obsfrac^2}{12},
	\label{eq:powerspec-missing}
\end{equation}
with $0\le\tilde k\le1$, where $K(\tau)$ is the spectral form factor of the parent ensemble, with $\tau$ the Heisenberg time:~\cite{Haake2018} $K(\tau)=\tau$ for the GUE (Ref.~\onlinecite{Bialous2016PRL}) and $K(\tau)=2\tau-\tau\ln(1+2\tau)$ for the GOE, $\tau\le1$ [Eq.~(13) of Ref.~\onlinecite{Dietz2017PRE}]. The power spectrum depends on $\obsfrac$ particularly sensitively.~\cite{Bialous2016PRL} Equation~\eqref{eq:powerspec-missing} models the complete spectrum by the parent random-matrix ensemble. It therefore omits the non-universal contributions of the shortest periodic orbits, confined to single bonds, which affect the long-range statistics of graphs and cannot be removed by unfolding [p.~7 of Ref.~\onlinecite{Dietz2017PRE}].

In Eqs.~\eqref{eq:missing-nnsd} and~\eqref{eq:powerspec-missing}, $s$, $L$ and the subtraction $q$ in $\delta_q$ refer to unit mean spacing of the observed levels [Eq.~(3) of Ref.~\onlinecite{Bohigas2004PLB}]. If the levels are unfolded with Weyl's law for the complete spectrum, the observed mean spacing is $1/\obsfrac$; with $x=s/\obsfrac$ and $L_{\mathrm c}=L/\obsfrac$ the expressions then read $p_{\mathrm c}(x)=\sum_n\obsfrac(1-\obsfrac)^nP(n,x)$, $\sigma^2(L_{\mathrm c})=\obsfrac(1-\obsfrac)L_{\mathrm c}+\obsfrac^2\Sigma^2(L_{\mathrm c})$ and $\delta_3(L_{\mathrm c})=\obsfrac(1-\obsfrac)L_{\mathrm c}/15+\obsfrac^2\Delta_3(L_{\mathrm c})$, and the subtraction in $\delta_q$ becomes $q/\obsfrac$, which divides $\delta_q$ by $\obsfrac$, so the power spectrum in these units is compared with $\avg{S(\tilde k)}/\obsfrac^2$. The experimental papers unfold the measured spectra with Weyl's law, for the complete spectrum or, with doublets, for the reduced one (Sec.~\ref{sec:analysis}), and print the expressions in the observed-spacing form [Eqs.~(2)--(5) of Ref.~\onlinecite{Bialous2016PRL}; Eqs.~(11)--(13) of Ref.~\onlinecite{Dietz2017PRE}; Eqs.~(6), (8) and~(10) of Ref.~\onlinecite{Farooq2024PRE}] without stating a rescaling of the measured spacings; for $\obsfrac\approx0.96$ the two readings differ by a rescaling of $s$ and $L$ by about 4\%. Weyl unfolding suits graphs: the smooth counting function is fixed by the measured total optical length, up to a constant that does not affect the measures, so no fit can absorb the missing levels, and these appear as jumps in the fluctuating counting function [Fig.~4 of Ref.~\onlinecite{Dietz2017PRE}].

\subsubsection{Parametric statistics}\label{sec:parametric}
When a parameter $X$ of the graph, such as a bond length, is varied, the levels move. After the levels are unfolded and the parameter is unfolded to $x$ [Eqs.~(4)--(5) of Ref.~\onlinecite{Hul2009PRE}], which sets the velocity variance $\sigma=\avg{\dot\epsilon_i^{\,2}}$ to unity up to numerical estimation, the velocities $\dot\epsilon_i/\sqrt{\sigma}$ and curvatures $\ddot\epsilon_i/\sigma$, with dots denoting derivatives with respect to $x$, are compared with random-matrix predictions~\cite{Simons1993PRB,Zakrzewski1993PRE} [Eqs.~(9)--(10) and (16)--(17) of Ref.~\onlinecite{Hul2009PRE}; Eqs.~(12)--(13) and (16)--(17) of Ref.~\onlinecite{Hul2011PRE}]. Zakrzewski and Delande's curvature distribution, $P(k)\propto(1+k^2)^{-(\dyson+2)/2}$, refers to $k=\ddot\epsilon_i/(\pi\dyson\sigma)$,~\cite{Zakrzewski1993PRE} which differs from the curvature in units of $\sigma$ by the factor $\pi\dyson$. The autocorrelation function $c(x)=\avg{\dot\epsilon_i(\bar x)\,\dot\epsilon_i(\bar x+x)}$, not divided by $c(0)=\sigma$, correlates the velocities of the same level [Eq.~(6) of Ref.~\onlinecite{Hul2009PRE}; Eq.~(8) of Ref.~\onlinecite{Lawniczak2011CMSIM}], and $\tilde c(\omega,x)$ those of levels a distance $\omega$ apart.~\cite{Hul2009PRE} The minimal distances $C$ of neighboring levels at avoided crossings, rescaled to unit mean, $c=C/\avg{C}$, follow $P(c)=(2/\pi)\exp(-c^2/\pi)$ for the GOE~\cite{Zakrzewski1991PRL} [Eqs.~(18) and~(20) of Ref.~\onlinecite{Hul2009PRE}]. This distribution is finite at $c=0$: in the two-level approximation the avoided-crossing distribution has the form of the spacing distribution with $\dyson$ reduced by one, so that for the GUE $P(c)=(\pi/2)c\exp(-\pi c^2/4)$.~\cite{Zakrzewski1991PRL}

\subsection{Scattering statistics}\label{sec:scatstat}
Scattering statistics treat the elements of the measured scattering matrix at each frequency as random variables. Unlike the statistics of Sec.~\ref{sec:analysis}, they do not require resolved resonances and remain usable where absorption makes resonances overlap.~\cite{Kuhl2005JPA,Farooq2024PRE} For one-port measurements the scattering matrix is $S=\sqrt R\,\ee^{\ii\theta}$, and the Wigner reaction matrix is
\begin{equation}
\Kmat=\ii\frac{(\Smat-\hat I)}{(\Smat+\hat I)}, 
\end{equation}
with $K=u-\ii v$ [Eqs.~(1)--(2) of Ref.~\onlinecite{Hul2005JPA}; Eq.~(1) of Ref.~\onlinecite{Lawniczak2020PREb}]. It equals $-\ii$ times the normalized impedance, so that $v$ and $u$ are the normalized resistance and reactance, and $v$ is proportional to the local density of states at the coupling vertex.~\cite{Fyodorov2004JETPL,Lawniczak2019SR} The coupling of a channel $a$ is measured by its transmission coefficient $T_a=1-|\avg{S_{aa}}|^2$, with $T_a=1$, $\avg{S_{aa}}=0$, for perfect coupling.~\cite{Lawniczak2020PREb} Direct reflection at the coupling junction, $\avg{S_{aa}}\neq0$, is removed either through the average scattering matrix [Eq.~(4) of Ref.~\onlinecite{Hul2005JPA}] or with the measured radiation impedance~\cite{Hemmady2005PRL} [Eq.~(9) of Ref.~\onlinecite{Hul2005JPA}; Eq.~(3) of Ref.~\onlinecite{Lawniczak2008PRE}]. Absorption is measured by $\absorb=2\pi\Gamma/\Delta$, the width of a resonance in units of the mean spacing, and is fitted so that the theoretical mean reflection coefficient equals the measured one,~\cite{Hul2005JPA,Lawniczak2010PRE} in several papers for microwave network realization.~\cite{Lawniczak2008PRE,Lawniczak2011CMSIM} 

For a perfectly coupled channel the distributions of $R$, $v$ and $u$ follow from the distribution $P_0(x)$ of $x=(1+R)/(1-R)$ [Eqs.~(13)--(15) of Ref.~\onlinecite{Farooq2024PRE} for $R$ and $v$; Eqs.~(14)--(16) of Ref.~\onlinecite{Lawniczak2023PRE} for $R$, $v$ and $u$];~\cite{Fyodorov2004JETPL,Savin2005JETPL,Fyodorov2005JPA} the experimental papers use analytic forms of $P_0(x)$ for $\dyson=1$, 2 and 4 [Eqs.~(13)--(15) of Ref.~\onlinecite{Lawniczak2008PRE}; Eq.~(6) of Ref.~\onlinecite{Lawniczak2019SR}; Eq.~(13) of Ref.~\onlinecite{Lawniczak2023PRE}], and the first GOE study used interpolation formulae [Eqs.~(5), (6) and~(8) of Ref.~\onlinecite{Hul2005JPA}]. They follow from the random-matrix model of scattering of Mahaux and Weidenm\"uller, the Heidelberg approach, in which an effective non-Hermitian Hamiltonian couples the resonances to the channels [Eq.~(19) of Ref.~\onlinecite{Lawniczak2023PRE}].~\cite{Lawniczak2020PREb} These predictions assume one channel with perfect coupling, $\avg{S}=0$, which the measured $\Smat$ attains after the direct processes are removed, and uniform absorption, equivalent to many weakly coupled fictitious channels whose total width $\Gamma$ defines $\absorb$;~\cite{Fyodorov2005JPA,Lawniczak2023PRE} under these assumptions the single-channel distributions depend only on $\dyson$ and $\absorb$ [Eq.~(4) of Ref.~\onlinecite{Hul2005JPA}; Eqs.~(13)--(16) of Ref.~\onlinecite{Lawniczak2023PRE}]. For two-ports measurements, the elastic enhancement factor is
\begin{equation}
	W=\sqrt{\mathrm{var}(S_{aa})\,\mathrm{var}(S_{bb})}\,/\,\mathrm{var}(S_{ab}),\qquad \mathrm{var}(S_{ab})=\avg{|S_{ab}|^2}-|\avg{S_{ab}}|^2
	\label{eq:W}
\end{equation}
[Eq.~(2) of Ref.~\onlinecite{Lawniczak2010PRE}]. For $\dyson=1$ and 2, $W=2/\dyson$ for strongly overlapping resonances, $\absorb\gg1$, the Ericson regime,~\cite{Lawniczak2020PREb} independently of the coupling;~\cite{Lawniczak2010PRE} for isolated resonances $W$ reduces to the ratio of the second moment to the squared mean of the partial widths, which have a $\chi^2$ distribution with $\dyson$ degrees of freedom, the Porter--Thomas distribution for $\dyson=1$ and the exponential distribution for $\dyson=2$,~\cite{Haake2018} so that $W=1+2/\dyson$. The limits are thus 2 and 3 for the GOE and 1 and 2 for the GUE;~\cite{Lawniczak2010PRE,Farooq2024PRE} in between, $W$ depends on $\absorb$ and on the coupling.~\cite{Lawniczak2010PRE,Fyodorov2005JPA}

\section{Microwave networks}\label{sec:platform}

\subsection{From microwave networks to quantum graphs}\label{sec:mapping}
Hul \textit{et al.}\ showed that coaxial cables obey the telegraph equation and that junctions conserve current with a continuous voltage, which are the equations of the quantum graph of Sec.~\ref{sec:qg} with the propagation constant $\kappa=\omega\sqrt{\varepsilon}/c$ of a cable of physical length $d_e$ [Eqs.~(1)--(8) of Ref.~\onlinecite{Hul2004PRE}]. With the optical length $l_e=\sqrt{\varepsilon}\,d_e$ and $k=\omega/c=2\pi\nu/c$, $\kappa d_e=kl_e$; throughout this review the edge lengths $l_e$ of Sec.~\ref{sec:qg} are these optical lengths, used with this $k$, and $\Ltot$ is the total optical length, so that $\Nbar(\nu)\simeq2\Ltot\nu/c$. A junction of $d$ cables realizes a Neumann vertex of degree $d$. ~\cite{Hul2005JPA} The mapping holds below the first transverse mode, about \SI{33}{GHz} for the used microwave cables, far above all measurements.~\cite{Hul2004PRE} A Dirichlet vertex is made by closing a cable with a brass cap to which the inner and outer conductors are soldered.~\cite{Hul2012PRL,Lawniczak2014PRE} The cables absorption; numerical models include this with $\cableloss\approx0.0055$--\SI{0.0098}{m^{-1/2}},~\cite{Hul2004PRE,Farooq2025SR,Kurasov2025PRR} and attenuators  allow for the control of the increase in network absorption.~\cite{Lawniczak2008PRE} The flexible cables that connect a network to the vector network analyzer are equivalent to infinite leads.~\cite{Lawniczak2020PREa}

\subsection{Engineering symmetry classes}\label{sec:engineering}
The constructions below are junction networks, TRI and reciprocal, with statistics consistent with the GOE; circulator networks, which violate both, with statistics consistent with the GUE or, an incomplete crossover; symplectic networks, which combine networks with an antiunitary symmetry $\hat T^2=-1$, with statistics consistent with the GSE; and a TRI network with real symmetric vertex matrices whose statistics are close to the GUE (Sec.~\ref{sec:spectral}).~\cite{Lawniczak2023PRE,Farooq2024PRE}
\subsubsection{Vertex scattering matrices and self-adjointness}
A component acts as a graph vertex at all frequencies if its scattering matrix $\sigma(\nu)$ depends on frequency as that of a vertex with self-adjoint conditions [Eq.~(5) of Ref.~\onlinecite{Farooq2024PRE}; Eq.~(2) of Ref.~\onlinecite{Lawniczak2020PREb}].~\cite{Kostrykin1999JPA} Inserting a frequency-independent $\sigma$ into that relation gives $\sigma^2=\hat I$, so a unitary $\sigma$ qualifies only if it is also Hermitian. At a single wave number $k_0$, by contrast, every unitary $U$ is a vertex scattering matrix, since $A=(\hat I-U)/2$ and $B=(\hat I+U)/(2\ii k_0)$ satisfy the self-adjointness conditions of Ref.~\onlinecite{Kostrykin1999JPA} and give $\sigma(k_0)=U$, as a short calculation shows. Junctions, $\sigma=(2/d)J-\hat I$ with $J$ the matrix of ones [Eq.~(2) of Ref.~\onlinecite{Farooq2024PRE} for $d=3$], Dirichlet caps, $\sigma=-1$, and the hybrid couplers of Ref.~\onlinecite{Farooq2024PRE} (Eqs.~(3)--(4)) have real symmetric unitary matrices; since the cables are reciprocal, networks with these vertices are TRI. Networks whose vertices are all junctions have short-range statistics consistent with the GOE (Sec.~\ref{sec:goe-networks}); with hybrid couplers, a TRI network can have statistics close to the GUE.

\subsubsection{Isolators and circulators: violated TRI}
The first networks with broken TRI were constructed using Faraday isolators, which absorb the backward wave and so make the network open; between \SIlist{3.5;7.5}{GHz} their integrated NNSD departed from the GOE toward the GUE, most clearly at small spacings [Fig.~6 of Ref.~\onlinecite{Hul2004PRE}]. In later networks, circulators, which are non-reciprocal three-port devices, were used~\cite{Lawniczak2010PRE,Bialous2016PRL,Lawniczak2019SR} The scattering matrix of a circulator is a cyclic permutation, unitary but not Hermitian, and approximately frequency independent in its operating band [Eq.~(4) of Ref.~\onlinecite{Lawniczak2020PREb}]; it therefore coincides with the scattering matrix of a self-adjoint vertex only at a reference frequency $\nu_0$. Narrowing the band does not remove this obstruction but bounds the error: Ref.~\onlinecite{Lawniczak2020PREb} analyzed bands of \SI{307.69}{MHz}, within which the self-adjoint vertex matrix of its Eq.~(2) differs from $\sigma(\nu_0)$ to first order by $(\hat I-\sigma^2(\nu_0))(\nu-\nu_0)/(\nu+\nu_0)$, a few percent by our estimate. Over wider bands circulator networks are not self-adjoint metric graphs, and the analogy holds at the level of scattering matrices and random-matrix statistics [Ref.~[61] of Ref.~\onlinecite{Lawniczak2023PRE}]. Four\cite{Lawniczak2010PRE} or five\cite{Bialous2016PRL} circulators in six-vertex networks give statistics consistent with the GUE; a single circulator replacing one vertex of a tetrahedral network gives an incomplete GOE--GUE crossover.\cite{Yunko2020PRE,Bialous2024PRE} Theorems proved for self-adjoint graphs, such as the interlacing bounds of Sec.~\ref{sec:interlacing}, are therefore empirical statements for circulator networks.
\subsubsection{Symplectic networks}
\begin{figure}[!htbp]
	\centering
	\includegraphics[width=0.6\linewidth]{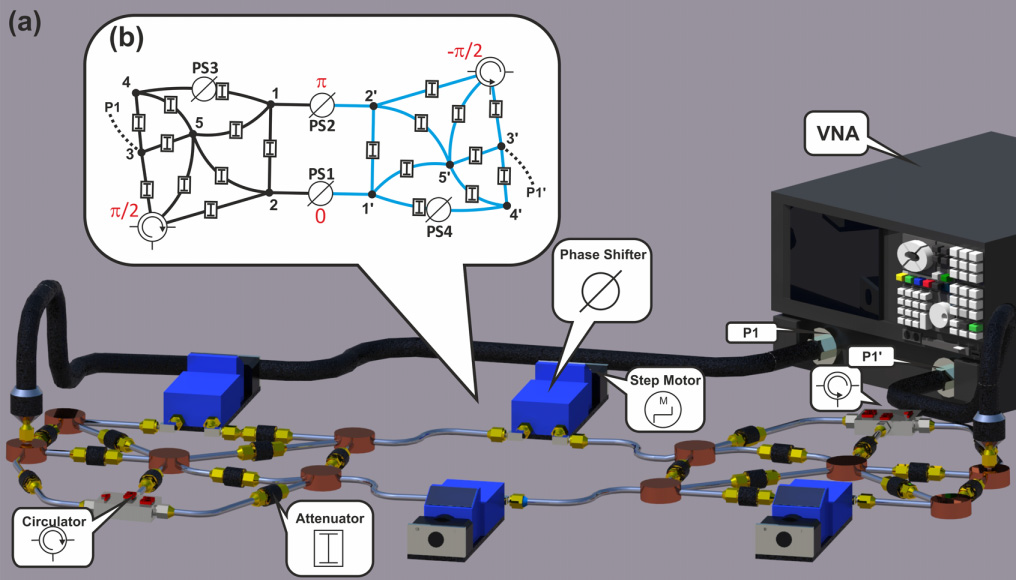}
	\caption{The network with symplectic symmetry: two identical GUE subgraphs with circulators of opposite orientation, joined by two cables with phase shifters that induce the relative phase $\pi$ (see text). Reprinted figure with permission from M.~{\L}awniczak, A.~Akhshani, O.~Farooq, M.~Bia{\l}ous, S.~Bauch, B.~Dietz, L.~Sirko, Phys. Rev. E \textbf{107}, 024203 (2023).~\cite{Lawniczak2023PRE} Copyright (2023) by the American Physical Society.}
	\label{fig:fig1}
\end{figure}

The GSE, usually associated with half-integer spin, can also be realized in spinless systems. Following Joyner, M\"uller and Sieber~\cite{Joyner2014EPL} and its first microwave realization,~\cite{Rehemanjiang2016PRL} two identical GUE subgraphs with circulators of opposite orientation are joined by two cables in which phase shifters induce a relative phase $\pi$, and the spectrum consists of Kramers doublets [Fig.~\ref{fig:fig1}; p.~4 of Ref.~\onlinecite{Lawniczak2023PRE}]. 
A phase shifter changes a length, so the phase it adds grows with frequency; Rehemanjiang \textit{et al.}\ therefore realized the relative phase $\pi$ on a cut of constant relative phase, assembled from measurements at many phase-shifter settings.~\cite{Rehemanjiang2016PRL} With one lead in each subgraph, the two-port measurement acts as a single-channel one.~\cite{Lawniczak2023PRE}

\subsubsection{TRI unidirectional graphs from hybrid couplers}
Hybrid couplers, whose matrices have zero diagonal and so do not back-scatter, were used to build a TRI network from two unidirectional halves coupled by two T-junctions [Fig.~1 of Ref.~\onlinecite{Farooq2024PRE}]. Without the junctions the network splits into two halves that time reversal maps onto each other, so neither half has TRI, and the network has doubly degenerate levels with GUE statistics.\cite{Akila2015JPA} The same mechanism gives GUE doublets in chaotic TRI billiards with threefold rotational but no reflection symmetry.\cite{Leyvraz1996JPA} Back-scattering at the T-junctions couples the halves and splits the doublets.~\cite{Farooq2024PRE} For a TRI network without further symmetry random-matrix theory predicts GOE statistics;~\cite{Haake2018} since the computed splittings (Sec.~\ref{sec:spectral}) are small compared with the mean level spacing, $c/(2\Ltot)\approx\SI{19}{MHz}$ for $\Ltot=\SI{7.955}{m}$ [Sec.~III of Ref.~\onlinecite{Farooq2024PRE}], the network remains close to the limit of two degenerate GUE sectors.

\subsection{Measurement and data analysis}\label{sec:measurement}
A vector network analyzer, such as the Agilent E8364B, measures the complex scattering matrix through flexible cables that act as leads.~\cite{Hul2005JPA,Lawniczak2023PRE} An electronic calibration module is used to calibrate it before measurements are carried out.~\cite{Lawniczak2020PREa,Lawniczak2021SRb} For the reaction matrix the radiation impedance is measured on the coupling connector with its other arms terminated by \SI{50}{\ohm} loads.~\cite{Lawniczak2008PRE} In the time domain, the network is probed with short Gaussian pulses and the transmitted signal is recorded (Sec.~\ref{sec:scattering});~\cite{Bialous2021PREb,Akhshani2023PRE} in Ref.~\onlinecite{Bialous2021PREb} their spectrum covered about 115 resonances.

Ensembles are generated with phase shifters, which change a few bond lengths at fixed, or not, total length, e.g.\ four bonds in steps of \SI{0.42}{cm} at $\Ltot=7.04\pm\SI{0.02}{m}$ for 30 networks [Fig.~1 of Ref.~\onlinecite{Dietz2017PRE}]. Resonances are identified in the measured spectra, for example as dips in the reflected power or in $|\det\Smat|$ [Fig.~2 of Ref.~\onlinecite{Lawniczak2019PRL}].~\cite{Hul2004PRE} Absorption limits the resolution: resonances closer than their half-width sometimes are seen as one, and about 96--97\% of the levels were identified in TRI networks below \SI{6}{GHz}~\cite{Dietz2017PRE} and about 96\% in circulator networks above \SI{7}{GHz}.~\cite{Bialous2016PRL} Missing levels are found as gaps in the level lines of an ensemble and as jumps in the fluctuating counting function after Weyl unfolding [Figs.~3--4 of Ref.~\onlinecite{Dietz2017PRE}]; the fraction $\obsfrac$ is then fixed by fitting the missing-level expressions of Sec.~\ref{sec:missing}, most sensitively with the power spectrum.~\cite{Bialous2016PRL}

Each experiment has two numerical companions. Eigenvalues of the closed, lossless graph computed from the secular equation with the measured lengths test the random-matrix class with complete and much longer spectra;~\cite{Hul2004PRE,Dietz2017PRE,Lawniczak2023PRE} calculations or random-matrix simulations with the measured absorption are compared with the measured realizations.~\cite{Akhshani2023PRE,Lawniczak2023PRE,Kurasov2025PRR}

\section{Spectral statistics of microwave networks}\label{sec:spectral}

The levels analyzed here are measured resonance frequencies of open, absorbing networks, used as estimates of the eigenvalues of the closed graph under the conditions of Sec.~\ref{sec:qg}, and compared with random-matrix predictions (Sec.~\ref{sec:analysis}) and with computed eigenvalues (Sec.~\ref{sec:measurement}).

\subsection{GOE networks}\label{sec:goe-networks}
\begin{figure}[!htbp]
	\centering
	\includegraphics[width=0.7\linewidth]{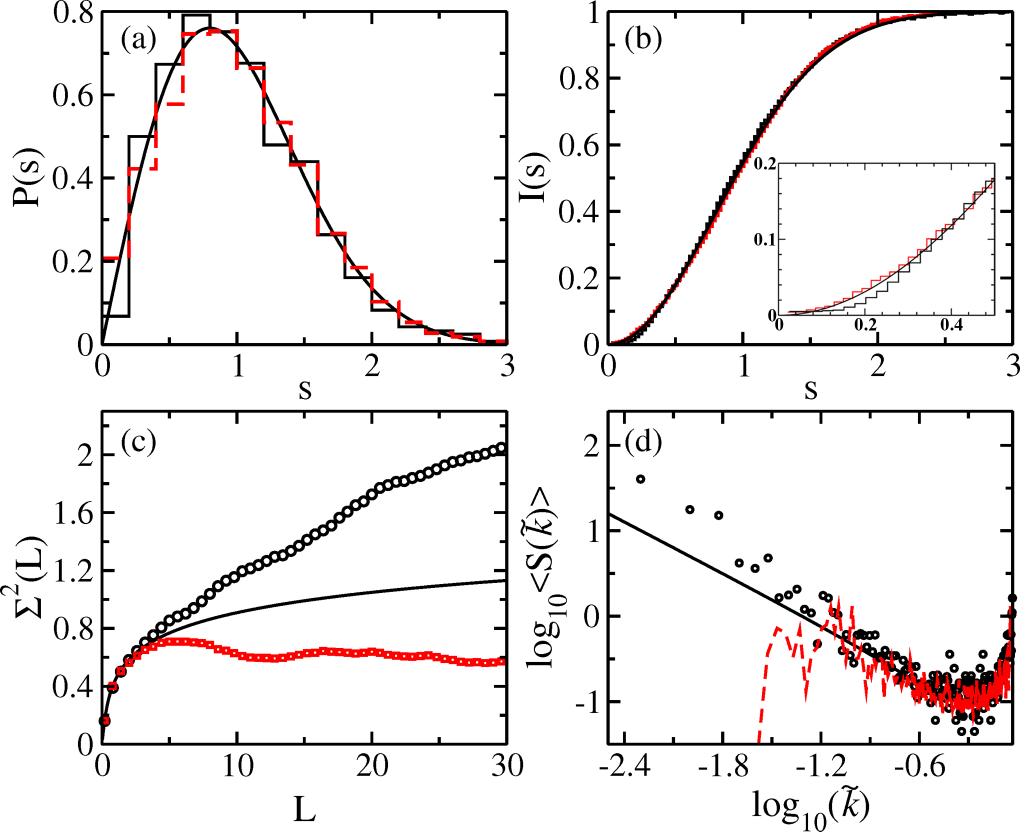}
	\caption{(a) NNSD, (b) integrated NNSD, (c) number variance and (d) power spectrum of 30 TRI six-vertex networks, measured (black) and computed (red), compared with the GOE (lines). Reprinted figure with permission from B.~Dietz, V.~Yunko, M.~Bia{\l}ous, S.~Bauch, M.~{\L}awniczak, L.~Sirko, Phys. Rev. E \textbf{95}, 052202 (2017).~\cite{Dietz2017PRE} Copyright (2017) by the American Physical Society.}
	\label{fig:fig2}
\end{figure}

In ten realizations of the defined network, the measured resonance frequencies agreed with the eigenvalues computed from the secular equation to a relative accuracy of order $10^{-3}$, and the integrated NNSD of the 2220 measured levels followed the GOE [Figs.~2--3 of Ref.~\onlinecite{Hul2004PRE}]. The spectral rigidity of one of these networks, obtained from 229 measured and 237 computed levels, lay above the GOE curve for $2.5<L<5$ in both cases; for larger $L$ the computed $\Delta_3$ saturated, in agreement with Berry's semiclassical theory,~\cite{Berry1985PRSA} and the measured one fell below the GOE curve for $L>10$, which the authors attributed to the loss of about 3\% of the levels [Fig.~4 of Ref.~\onlinecite{Hul2004PRE}]. Dietz \textit{et al.}\ measured 30 realizations of fully connected six-vertex networks, with about 210 levels each below \SI{6}{GHz}, and averaged the measures over every third level sequence to ensure statistical independence [Fig.~\ref{fig:fig2}; p.~4 of Ref.~\onlinecite{Dietz2017PRE}]. 
The short-range statistics agreed with the GOE. Beyond $L\approx3$ for $\Sigma^2(L)$ and below $\log_{10}\tilde k\approx-0.9$ for the power spectrum, the measured curves lay above the GOE predictions, whereas the curves computed from complete sequences of up to 2000 levels saturated below them, so that missing levels alone could not explain the deviations [Fig.~5 and p.~5 of Ref.~\onlinecite{Dietz2017PRE}]. The length spectrum, computed from 1800 levels, traced the deviations of the complete spectra to periodic orbits confined to single bonds by back-scattering at the vertices [Figs.~6--7 of Ref.~\onlinecite{Dietz2017PRE}]. At a Neumann vertex of degree $d$ the back-reflection probability $(1-2/d)^2$ exceeds the transmission probability $(2/d)^2$ into each other bond for $d>4$; at the degree-5 vertices of these networks it is 0.36 against 0.16 (from the vertex amplitudes of Sec.~\ref{sec:qg}). Raising the reflection at fixed valency instead, by a reactance to ground at each node of a tetrahedral network, moved the computed NNSD from the GOE toward the Poisson distribution, because strong reflection isolates the bonds [Fig.~3 of Ref.~\onlinecite{Ghutishvili2023}]. Bia{\l}ous and Sirko found significant deviations of $\Delta_3$ from random-matrix theory for $L>5$, with TRI preserved and weakly broken by one circulator, and attributed this non-universal saturation to the same short orbits [Figs.~3(c)--(d) of Ref.~\onlinecite{Bialous2024PRE}].

\subsection{GUE networks and the GOE--GUE crossover}
\begin{figure}[!htbp]
	\centering
	\includegraphics[width=0.5\linewidth]{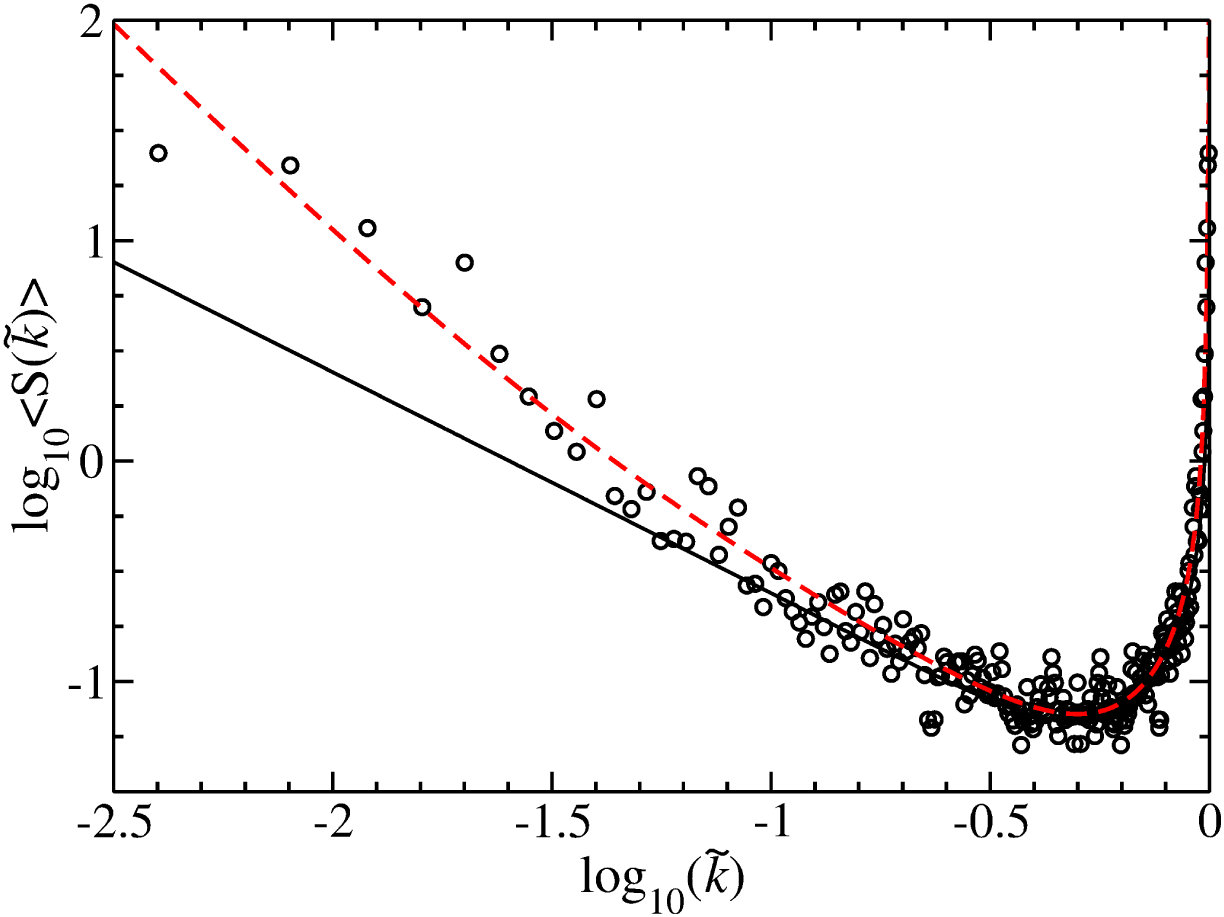}
	\caption{Average power spectrum of the circulator networks (circles), compared with the GUE for a complete spectrum (solid line) and with the missing-level expression (dashed line), which fixes $\obsfrac=0.965\pm0.005$. Reprinted figure with permission from M.~Bia{\l}ous, V.~Yunko, S.~Bauch, M.~{\L}awniczak, B.~Dietz, L.~Sirko, Phys. Rev. Lett. \textbf{117}, 144101 (2016).~\cite{Bialous2016PRL} Copyright (2016) by the American Physical Society.}
	\label{fig:fig3}
\end{figure}

Bia{\l}ous \textit{et al.}\ measured 30 realizations of six-vertex networks with five circulators, with 250 resonances each, about 4\% fewer than Weyl's law predicts.~\cite{Bialous2016PRL} The NNSD followed the GUE, but $\Sigma^2$, $\Delta_3$ and the power spectrum did not. Since the short-range statistics excluded a mixing of classes, the authors turned to missing levels: with $\obsfrac=0.965$ the expressions of Sec.~\ref{sec:missing} described all measures, and the power spectrum, Eq.~\eqref{eq:powerspec-missing}, fixed $\obsfrac=0.965\pm0.005$ (Fig.~\ref{fig:fig3}).~\cite{Bialous2016PRL} 

In the Ref.~\onlinecite{Dietz2017PRE} was noted that circulators hinder back-scattering and concluded that these deviations from the GUE were exclusively due to missing levels (p.~6 of Ref.~\onlinecite{Dietz2017PRE}). For the TRI networks of Sec.~\ref{sec:goe-networks}, fits of the missing-level number variance and power spectrum to the measured curves gave the same value, $\obsfrac=0.965$, and computed spectra of 200 levels with 3.5\% of them removed at random reproduced the measured statistics, up to small differences where the short orbits contribute [Eqs.~(12)--(13), Fig.~8 of Ref.~\onlinecite{Dietz2017PRE}]. In both experiments $\obsfrac=0.965$ is consistent with the few percent of levels missing relative to Weyl's law. With one circulator, which breaks TRI, the measured NNSD showed an incomplete GOE--GUE crossover: fits of Eq.~\eqref{eq:crossover} gave $\xiTRI=1.0\pm0.2$ [Fig.~6 of Ref.~\onlinecite{Yunko2020PRE}] and $1.71\pm0.85$, against $0.11\pm0.05$ without the circulator [Fig.~3 of Ref.~\onlinecite{Bialous2024PRE}]. The numerical model of the network with broken TRI, a magnetic vector potential on all bonds, gave $\xiTRI=(7.4\pm0.3)\times10^{12}$, i.e.\ GUE statistics,~\cite{Bialous2024PRE} although already for $\xiTRI\approx1$ the distribution $P(s,\xiTRI)$ is close to the GUE.~\cite{Bialous2024PRE}

\subsection{GSE networks}
For the GSE network of Fig.~\ref{fig:fig1}, with one level per Kramers doublet (Sec.~\ref{sec:analysis}) and a detected fraction $\obsfrac=0.94$ of this reduced spectrum, the NNSD and number variance, averaged over 133 levels in each of 21 realizations, followed the GSE missing-level curves and differed from the GUE curves with the same fraction of missing levels [Fig.~2 and p.~4 of Ref.~\onlinecite{Lawniczak2023PRE}]. Small deviations from random-matrix theory, present in the measured spectra and in 1900 computed eigenvalues, were attributed to non-universal orbits confined to a small part of the graph.~\cite{Lawniczak2023PRE}

\subsection{A TRI network with statistics close to the GUE}
\begin{figure}[!hbp]
	\centering
	\includegraphics[width=1\linewidth]{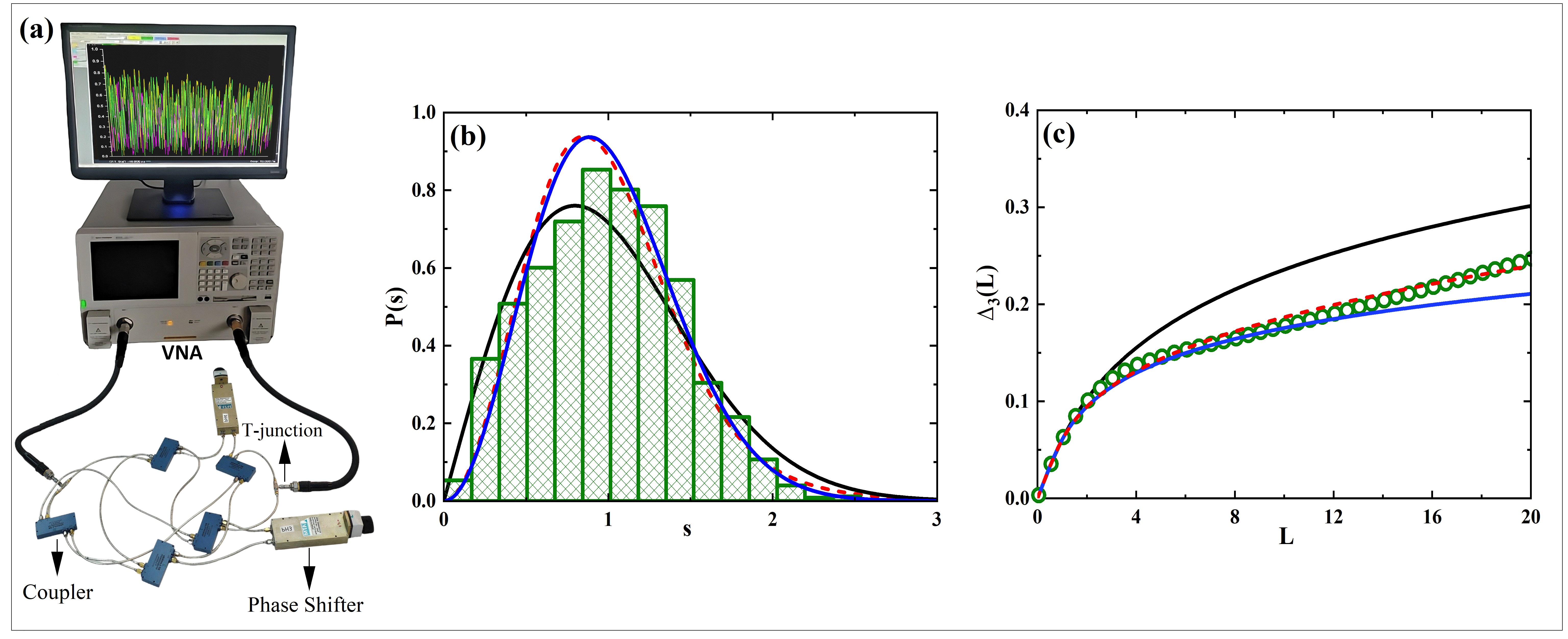}
	\caption{(a) Photograph of the measured TRI network: hybrid couplers form the two unidirectional halves, which are coupled by two T junctions; phase shifters generate the realizations, and two flexible cables connect the network to the vector network analyzer, which measures the two-port scattering matrix. (b) Measured NNSD of the reduced spectrum (histogram, 7488 spacings) and (c) measured spectral rigidity (circles), compared with the GOE (black) and GUE (blue) for a complete spectrum and with the GUE for $\obsfrac=0.96$ (red broken line). Adapted figure with permission from O.~Farooq, A.~Akhshani, M.~{\L}awniczak, M.~Bia{\l}ous, L.~Sirko, Phys. Rev. E \textbf{110}, 014206 (2024).\cite{Farooq2024PRE} Copyright (2024) by the American Physical Society.}
	\label{fig:fig4}
\end{figure}

The TRI network of two coupled unidirectional halves (Sec.~\ref{sec:engineering}) has nearly degenerate doublets.  The network was measured in 50 realizations generated by two phase shifters [Fig.~\ref{fig:fig4}(a); Sec.~III of Ref.~\onlinecite{Farooq2024PRE}].

Without the T junctions the computed graph has exactly degenerate doublets; with them, back-scattering splits the doublets by \SIrange{0.3}{3.9}{MHz} in the computed spectra, below the experimental resolution of \SI{15}{MHz}, and the computed splittings of 7900  doublets, normalized to unit mean, followed the exponential (Poisson) distribution closely [Figs.~7--9 of Ref.~\onlinecite{Farooq2024PRE}]. One level per unresolved doublet was therefore counted (Sec.~\ref{sec:analysis}), so that $\obsfrac=0.96$ is the detected fraction of this reduced spectrum, about 4\% of the unresolved doublets having been missed [Sec.~III of Ref.~\onlinecite{Farooq2024PRE}]. The measured $\Delta_3$ was close to the GUE missing-level curve for $\obsfrac=0.96$ (Fig.~\ref{fig:fig4}(c)), while the measured NNSD was shifted to larger spacings than the GUE [Fig.~\ref{fig:fig4}(b); Fig.~3 of Ref.~\onlinecite{Farooq2024PRE}]. The computed NNSD of the reduced spectrum was also slightly shifted, and the computed $\Delta_3$ departed significantly from the GUE; the authors proposed back-scattering at the T junctions and insufficiently complex wave dynamics of the unidirectional graphs as possible causes [Fig.~8 and Sec.~IV of Ref.~\onlinecite{Farooq2024PRE}]. Superconducting waveguide networks built by another group also showed random-matrix spectral fluctuations.~\cite{Dietz2024PRE}

\subsection{Intermediate statistics}\label{sec:intermediate}
The graph $C_3C_4C_3'$ of Akhshani \textit{et al.}\ consists of a triangle, a square and a second triangle of different sizes, with edges $l/e$, $l/\sqrt3$ and $l/\sqrt5$, where $l$ is a reference length and $e$ Euler's number, joined by edges $l/\pi$, so that its lengths are not rationally related [Fig.~5 and p.~4 of Ref.~\onlinecite{Akhshani2023PRE}]. The NNSD of 1811 computed eigenfrequencies lay between the Poisson and GOE forms, a fit of Eq.~\eqref{eq:BR} gave $\rho_1=0.496\pm0.019$, and $\Delta_3$ agreed very well with the Berry--Robnik rigidity for this $\rho_1$ [Fig.~5 of Ref.~\onlinecite{Akhshani2023PRE}]. These are numerical results for one closed graph; other polygon graphs have not been tested in the papers reviewed here.

\subsection{Parametric statistics}
Parametric statistics have been studied for five-vertex graphs with and without TRI,\cite{Hul2009PScr} computed for fully connected graphs\cite{Hul2009PRE,Hul2011PRE} and measured for fully connected networks with five and six vertices.\cite{Lawniczak2011APPA,Lawniczak2011CMSIM,Lawniczak2013PScr} For fully connected Neumann graphs with $n=4$--30 vertices, the integrated NNSD, the velocity distribution and the distribution of avoided crossings were GOE-like and depended little on size, whereas $c(x)$, $\tilde c(\omega,x)$ and the curvature distribution departed from the GOE for $n>6$ and were better described by coupled GOE matrices; the inverse participation ratio and the amplitude distribution of the wave functions pointed to localization [Figs.~3, 5 and~7--9 of Ref.~\onlinecite{Hul2009PRE}]. In the measured networks $c(x)$ departed from random-matrix theory, more for five than for six vertices, whereas the NNSD agreed with the GOE [Figs.~1, 2, 4 and~5 of Ref.~\onlinecite{Lawniczak2011APPA}]. With COE vertex matrices these statistics and the inverse participation ratio agreed with random-matrix theory for large graphs [Figs.~3--6 of Ref.~\onlinecite{Hul2011PRE}; Fig.~4 of Ref.~\onlinecite{Lawniczak2011CMSIM}]. This parallels Sec.~\ref{sec:goe-networks}: Neumann vertices of large degree single out back-scattering, COE vertex matrices do not.

\subsection{What the statistics show}\label{sec:spectral-synthesis}
Sections~\ref{sec:goe-networks}--\ref{sec:intermediate} lead to three conclusions. First, the short-range statistics are consistent with the symmetry class of each construction, except for the shifted NNSD of the coupled unidirectional network; since they depend only weakly on $\obsfrac$ for $\obsfrac\gtrsim0.9$,\cite{Bialous2016PRL} they discriminate between the symmetry classes compared in each paper,\cite{Dietz2017PRE,Bialous2016PRL,Lawniczak2023PRE} although goodness-of-fit tests against other ensembles and crossover models were not reported. Second, the long-range statistics agree with random-matrix theory only up to $L\approx2.5$--5 mean spacings, depending on the network and the measure; beyond, the random missing level expressions fit the measured curves, yet computed complete spectra deviate too, because of short periodic orbits of the graph\cite{Hul2004PRE,Dietz2017PRE,Bialous2024PRE} or, in the coupled unidirectional network, for causes not yet established.\cite{Farooq2024PRE} Computed spectra of photonic-crystal waveguide graphs, proposed for silicon nanophotonics, likewise had spacing distributions close to the GOE, while $\Delta_3$ departed from the GOE at larger $L$ [Fig.~3 of Ref.~\onlinecite{Ma2022PRE}]. Third, the long-range statistics therefore test a model of the specific graph and are best compared with numerics for that graph.

\section{Scattering statistics of microwave networks}\label{sec:scattering}

This section collects the results obtained from the full scattering matrix of absorbing networks, analyzed with the measures and under the assumptions of Sec.~\ref{sec:scatstat}.

\subsection{Reflection coefficient and Wigner reaction matrix}
\begin{figure}[!htbp]
	\centering
	\includegraphics[width=0.6\linewidth]{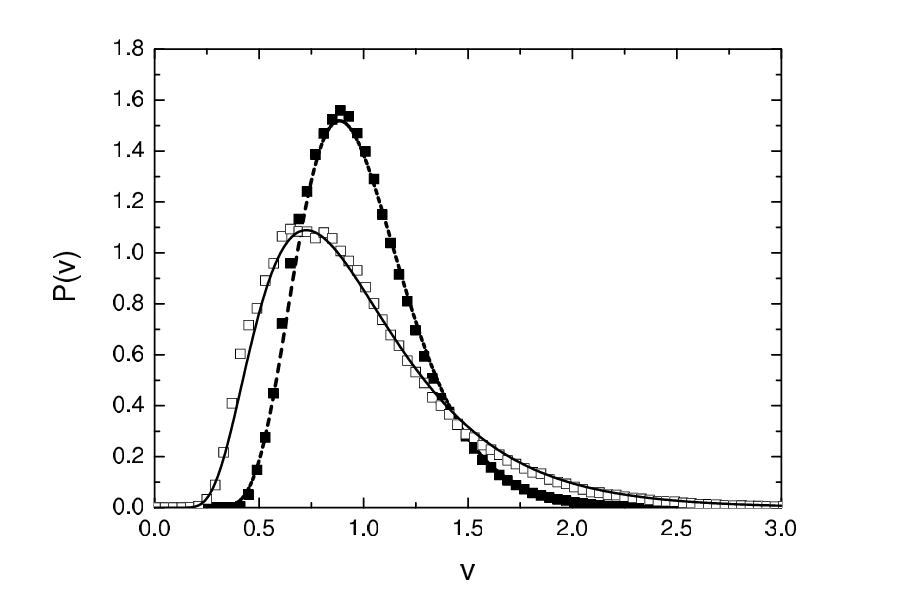}
	\caption{GOE: distribution $P(v)$ of the imaginary part of the reaction matrix measured for fully connected hexagon networks with TRI at mean absorption $\absorb=19.3$ (open squares; 88 realizations, 1~dB attenuators) and $\absorb=47.7$ (full squares; 74 realizations, 2~dB attenuators), compared with the GOE predictions for $\absorb=19.3$ (solid line) and $\absorb=47.7$ (dashed line). Reprinted figure with permission from M.~{\L}awniczak, O.~Hul, S.~Bauch, P.~{\v S}eba, L.~Sirko, Phys. Rev. E \textbf{77}, 056210 (2008).\cite{Lawniczak2008PRE} Copyright (2008) by the American Physical Society.}
	\label{fig:fig5}
\end{figure}

\textit{GOE networks.} Hul \textit{et al.}\ measured the first reaction-matrix distributions of absorbing networks, tetrahedral networks with one attenuator (184 realizations, mean $\absorb=3.8$, $5.2$ and $6.7$): with direct processes removed through $\avg{S}$, $P(v)$ agreed with theory at the two lower absorptions, and $P(u)$ agreed well except slightly below theory in the center [Figs.~3--4 of Ref.~\onlinecite{Hul2005JPA}]; with the radiation-impedance approach, $P(u)$ agreed very well and $P(v)$ lay slightly below theory at the peaks for the outer two absorptions [Figs.~5--6 of Ref.~\onlinecite{Hul2005JPA}]. Hexagon networks with an attenuator in every bond reached $\absorb=19.3$ and $47.7$, where $P(R)$, $P(v)$ and $P(u)$ agreed with the GOE results [Fig.~\ref{fig:fig5}; Figs.~3, 5 and~7 of Ref.~\onlinecite{Lawniczak2008PRE}]; the same measurements, with $\absorb$ refitted, appear with mean values 20.1 and 50.6 in [Ref.~\onlinecite{Lawniczak2011CMSIM} (Figs.~5--6)].

\begin{figure}[!htbp]
	\centering
	\includegraphics[width=0.5\linewidth]{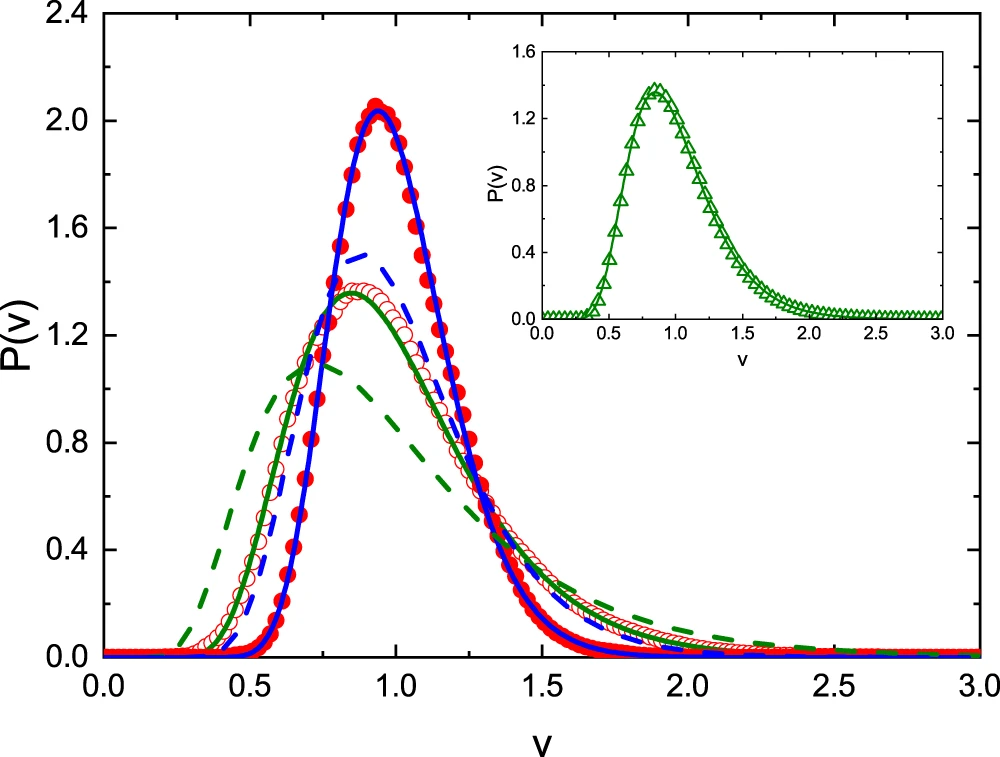}
	\caption{GUE: distribution $P(v)$ measured for circulator networks, which break TRI, at $\absorb=19.4$ (open circles) and $\absorb=48.4$ (full circles), compared with the GUE predictions (solid lines; green for $\absorb=19.4$, blue for $\absorb=48.4$) and with the GOE predictions for the same $\absorb$ (dashed lines). At equal absorption the GUE distributions are higher and shifted to larger $v$; compare Fig.~\ref{fig:fig5}. Inset: exact $P(v)$ for $\absorb=19.4$ (line) and its large-absorption approximation (triangles). Reproduced from M.~{\L}awniczak and L.~Sirko, Sci. Rep. \textbf{9}, 5630 (2019),\cite{Lawniczak2019SR} under a Creative Commons Attribution 4.0 International License (CC BY 4.0).}
	\label{fig:fig6}
\end{figure}

\textit{GUE networks.} Circulator networks with an attenuator on every edge (250 and 251 realizations, for effective $\absorb=19.4\pm3.8$, and $48.4\pm4.5$, respectively) gave $P(R)$, $P(v)$ and $P(u)$ in agreement with the GUE, whose curves are more sharply peaked than the GOE ones at the same $\absorb$ and, for $P(v)$, shifted to larger $v$ [Fig.~\ref{fig:fig6}; Figs.~3--5 of Ref.~\onlinecite{Lawniczak2019SR}]. The off-diagonal elements, measured at $\absorb=5.39$ and $25.77$ (1500 and 983 realizations), agreed with the exact $\dyson=2$ results; they were strongly non-Gaussian at the weaker absorption, and those of $\Kmat$ became Gaussian only for complete overlap of resonances [Figs.~2--3 of Ref.~\onlinecite{Lawniczak2020PREb}]. The TRI network of coupled unidirectional graphs gave $P(R)$ and, at $\absorb=4.9\pm0.5$, $P(v)$ consistent with $\dyson=2$, and $W$ slightly above the GUE prediction [Figs.~4--6 of Ref.~\onlinecite{Farooq2024PRE}].

\begin{figure}[!htbp]
	\centering
	\includegraphics[width=1\linewidth]{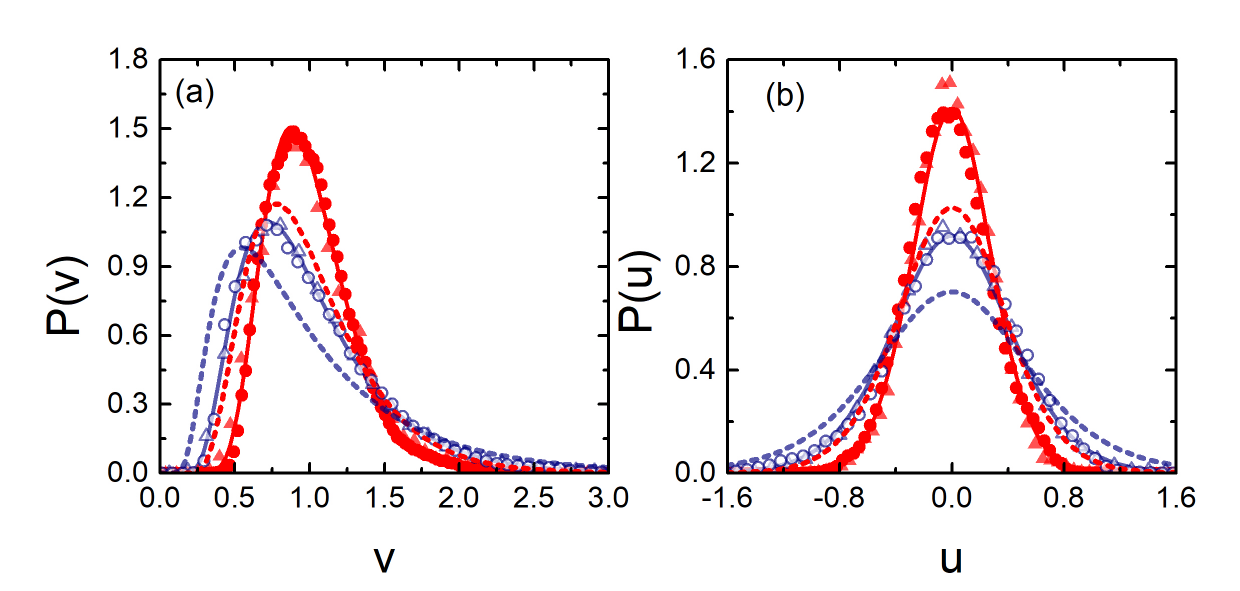}
	\caption{GSE: distributions of (a) the imaginary part $v$ and (b) the real part $u$ of the reaction matrix measured for the symplectic network of Fig.~\ref{fig:fig1} with 1~dB (blue circles) and 2~dB (red dots) attenuators, compared with the GSE predictions for $\absorb=5.7$ and $12.8$ (solid lines), random-matrix simulations (triangles) and the GUE predictions for the same $\absorb$ (dashed lines). Reprinted figure with permission from M.~{\L}awniczak, A.~Akhshani, O.~Farooq, M.~Bia{\l}ous, S.~Bauch, B.~Dietz, L.~Sirko, Phys. Rev. E \textbf{107}, 024203 (2023).\cite{Lawniczak2023PRE} Copyright (2023) by the American Physical Society.}
	\label{fig:fig7}
\end{figure}

\textit{GSE networks.} The absorbing symplectic network, measured with one lead in each half, gave $\absorb=5.7\pm0.1$ and $12.8\pm0.2$ (41 and 81 realizations), confirmed by random-matrix simulations.~\cite{Lawniczak2023PRE} The measured $P(v)$ and $P(u)$ and the distribution of the rescaled reflection coefficient agreed with GSE simulations [Fig.~\ref{fig:fig7}; Figs.~3, 4 and~6 of Ref.~\onlinecite{Lawniczak2023PRE}]. The rescaled reflection amplitude distinguished the GSE from the GUE at $\absorb=5.7$ but not at $\absorb=12.8$ according to numerical results [Fig.~5 of Ref.~\onlinecite{Lawniczak2023PRE}]; the unrescaled amplitude followed the GSE prediction at $\absorb=5.6$ and, in a circulator network, the GUE prediction at $\absorb=5.1$ [Fig.~3 of Ref.~\onlinecite{Lawniczak2023APPA}]. No effect of the non-universal short orbits was visible in this absorbing network.~\cite{Lawniczak2023PRE} Che \textit{et al.}\ found that off-diagonal elements of GSE networks within one spin block and between blocks are distributed differently, contrary to random-matrix theory, and reproduced this with a coupling of reduced rank.~\cite{Che2025PRE}

\subsection{What the data show}
Since $\absorb$ is fitted so that the theory reproduces the measured mean reflection coefficient (Sec.~\ref{sec:scatstat}), the comparisons above test the distributions beyond this mean, with no further free parameter. Independent checks are simulations fitted to correlation functions,~\cite{Lawniczak2023PRE} the joint use of $P(v)$ and $P(u)$,~\cite{Lawniczak2019SR} and $W$, which for $\absorb\gg1$ depends only weakly on $\absorb$.~\cite{Lawniczak2010PRE} Neither $W$ nor the single-channel distributions distinguish broken TRI from a TRI network with statistics close to the GUE,~\cite{Farooq2024PRE} and $W$, which requires transmission between two-ports, is undefined in the GSE network: its two-ports form one Kramers-degenerate channel, for which symplectic symmetry makes the $2\times2$ $S$ matrix diagonal (Eq.~(11) of Ref.~\onlinecite{Lawniczak2023PRE}).~\cite{Lawniczak2023PRE} Small deviations in the center of $P(u)$, of unknown origin, recur in the GOE and GUE data.~\cite{Hul2005JPA,Lawniczak2019SR}

\subsection{Elastic enhancement factor}
\begin{figure}[!htbp]
	\centering
	\includegraphics[width=0.6\linewidth]{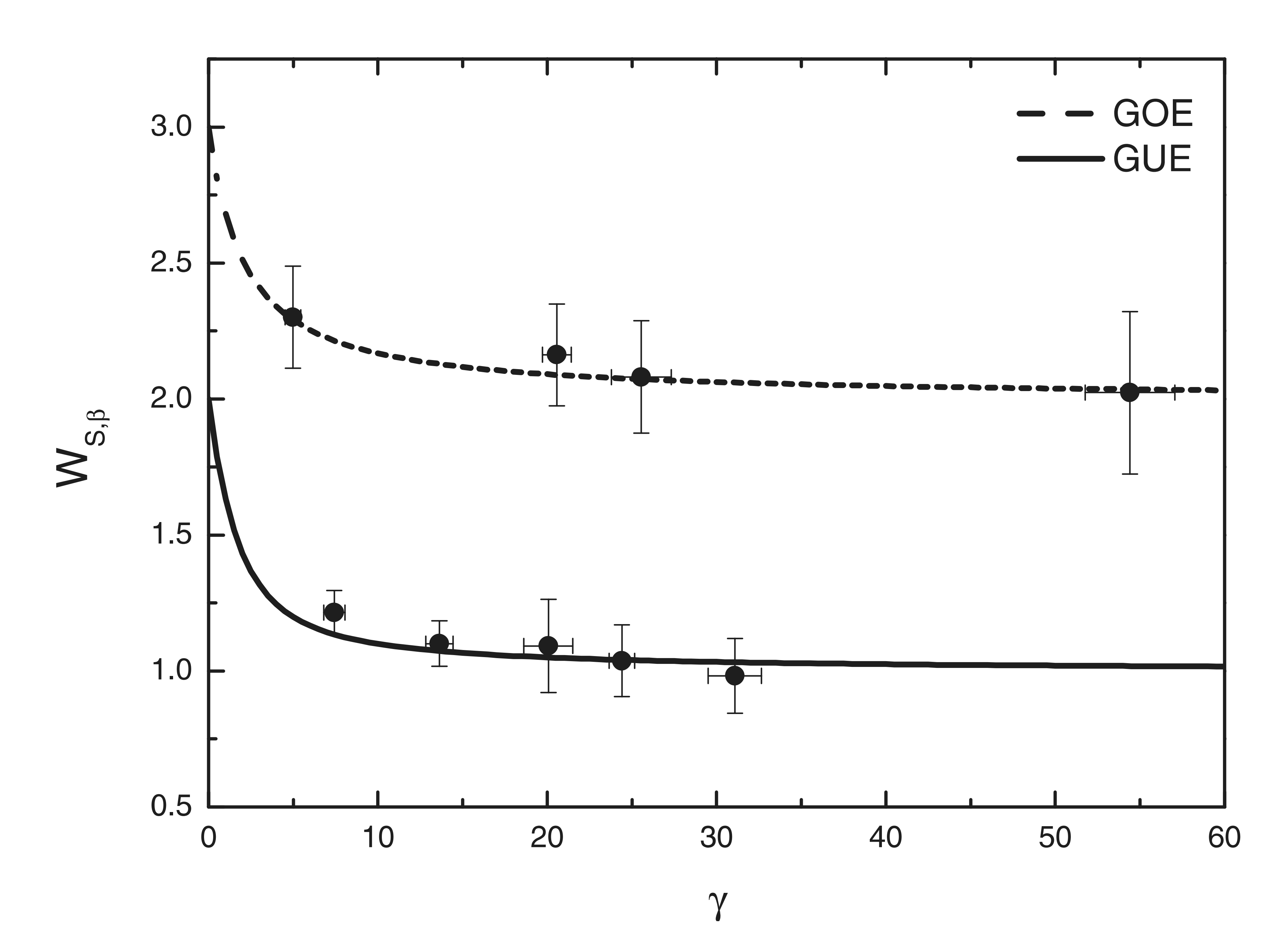}
	\caption{Enhancement factor $W$ of hexagon networks without (upper points) and with four circulators (lower points) versus $\absorb$, compared with the GOE (dashed) and GUE (solid) predictions. Reprinted figure with permission from M.~{\L}awniczak, S.~Bauch, O.~Hul, L.~Sirko, Phys. Rev. E \textbf{81}, 046204 (2010).~\cite{Lawniczak2010PRE} Copyright (2010) by the American Physical Society.}
	\label{fig:fig8}
\end{figure}

For hexagon networks without circulators $W$ agreed in general with the GOE prediction for $\absorb\simeq5$ to $54$, with $W=2.30\pm0.19$ (sample standard deviation over network configurations) at $\absorb\simeq5$; with four circulators it agreed with the GUE prediction, close to one, for $7<\absorb<32$ (Fig.~\ref{fig:fig8}).~\cite{Lawniczak2010PRE} The rise toward $W=3$ at weak absorption could not be tested, because the cables themselves absorb.~\cite{Lawniczak2010PRE} By our estimate, the substitution $k\to k+\ii\cableloss\sqrt k$, with $k=2\pi\nu/c$ and optical lengths (Sec.~\ref{sec:mapping}), gives resonance widths $2\cableloss\sqrt k$ on a mean spacing $\pi/\Ltot$, so cable loss alone yields $\absorb=4\cableloss\Ltot\sqrt k\simeq3.1$ for $\Ltot=\SI{7.2}{m}$ at \SI{7}{GHz} and $\cableloss=\SI{0.009}{m^{-1/2}}$ [values from Refs.~\onlinecite{Bialous2016PRL} and~\onlinecite{Hul2004PRE}]; the regime $\absorb\ll1$ needs shorter networks, lower frequencies or cables with lower loss. Later circulator networks gave $W=1.23\pm0.22$ and $1.13\pm0.12$ at $\absorb=5.39$ and $25.77$, close to the GUE predictions $1.28$ and $1.07$ and far from the GOE values $2.19$ and $2.04$ [Table~I of Ref.~\onlinecite{Lawniczak2020PREb}].

\subsection{Time-domain scattering}
\begin{figure}[!htbp]
	\centering
	\includegraphics[width=0.4\linewidth]{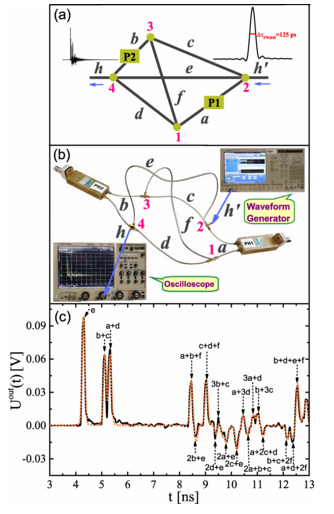}
	\caption{Time-domain measurement on a four-vertex network. (a) Scheme: a Gaussian pulse with a full width at half maximum of 125~ps enters through the lead $h'$ at vertex 2 and leaves through the lead $h$ at vertex 4; the phase shifters $P1$ and $P2$ change the lengths of the edges $a$ and $c$. (b) The network connected to the waveform generator and the oscilloscope. (c) Measured transmitted signal $U^{\mathrm{out}}(t)$ (black dotted line) and calculation with absorption (orange dotted line); each positive or negative peak is labeled by the lengths of the paths that produce it. Reprinted figure with permission from M.~Bia{\l}ous, P.~Dulian, A.~Sawicki, L.~Sirko, Phys. Rev. E \textbf{104}, 024223 (2021).\cite{Bialous2021PREb} Copyright (2021) by the American Physical Society.}
	\label{fig:fig9}
\end{figure}

\begin{figure}[!htbp]
	\centering
	\includegraphics[width=0.6\linewidth]{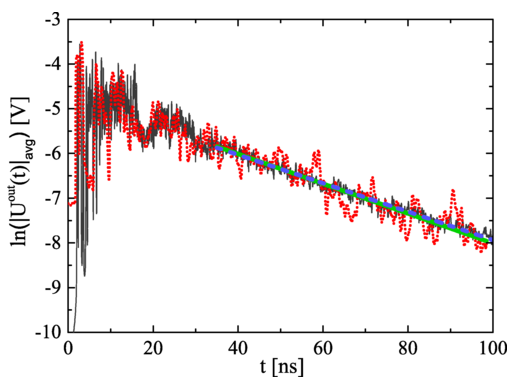}
	\caption{Long delay times: $\ln|U^{\mathrm{out}}(t)|$ of the four-vertex network averaged over six internal configurations (red dotted line) and over 100 computed realizations (black line), with linear fits giving the decay rates $a_{\mathrm{exp}}=-0.0333\pm\SI{0.0001}{ns^{-1}}$ (green line) and $a_{\mathrm{th}}=-0.0318\pm\SI{0.0001}{ns^{-1}}$ (blue dashed line). Reprinted figure with permission from M.~Bia{\l}ous, P.~Dulian, A.~Sawicki, L.~Sirko, Phys. Rev. E \textbf{104}, 024223 (2021).\cite{Bialous2021PREb} Copyright (2021) by the American Physical Society.}
	\label{fig:fig10}
\end{figure}

A short pulse transmitted through a graph becomes a sequence of copies, one per path, delayed by the path length and weighted by the vertex amplitudes.\cite{Smilansky2018JPA} In the experiment, a waveform generator fed Gaussian pulses with a full width at half maximum of 125~ps into a four-vertex network, a digital oscilloscope recorded the transmitted signal, and each peak was assigned to the paths whose length matches its delay (Fig.~\ref{fig:fig9}). Measured signals agreed with the theory with absorption. The isoscattering networks of Sec.~\ref{sec:shape} gave completely different signals, and the early peaks revealed the local structure next to the ports, including the boundary conditions [Fig.~\ref{fig:fig9}(c); Figs.~1--4 of Ref.~\onlinecite{Bialous2021PREb}]. At long delay times the modulus $|U(t)|$ of the transmitted signal, called the delay-time distribution in Refs.~\onlinecite{Bialous2021PREb} and~\onlinecite{Smilansky2018JPA} and distinct from the distribution of Wigner--Smith delay times of chaotic scattering, decayed exponentially when averaged over internal configurations of a four-vertex network, with a measured rate $a_{\mathrm{exp}}=-0.0333\pm\SI{0.0001}{ns^{-1}}$ from six configurations against $a_{\mathrm{th}}=-0.0318\pm\SI{0.0001}{ns^{-1}}$ from 100 computed realizations (Fig.~\ref{fig:fig10}).\cite{Bialous2021PREb} The Wigner time delay, the mean of the Wigner--Smith proper delay times, was generalized to a complex quantity for subunitary scattering and measured by another group in tetrahedral microwave graphs with broken TRI: its real and imaginary parts locate the zeros and poles of $\Smat$ [Eqs.~(4), (7) and~(8) of Ref.~\onlinecite{Chen2021}], and for uniform absorption the mean of its real part gives the fraction of poles whose imaginary parts exceed the absorption strength [Eq.~(9) and Fig.~3 of Ref.~\onlinecite{Chen2021PRL}].

\section{Hearing the shape of a graph}\label{sec:shape}
The spectrum of a simple graph with rationally independent edge lengths determines the graph,~\cite{Gutkin2001JPA} but graphs with commensurate lengths can be isospectral, and isospectral graphs can be made isoscattering properly by attaching leads.~\cite{Band2010JPA} Networks turn these statements into experiments. Four questions are taken in turn below: which invariants of a graph can be heard, how a local change of the graph shows in its spectrum, whether the spectrum or the scattering matrix defines the graph, and what the contact vertices cannot hear.

\subsection{Local changes and interlacing}\label{sec:interlacing}
Two spectra are level-$r$ interlaced if $\nu_{n-r}\le\tilde\nu_n\le\nu_{n+r}$, i.e.\ if the spectral shift $|\Delta N|$ between their counting functions never exceeds $r$ [Eq.~(2) of Ref.~\onlinecite{Yunko2020PRE}]; for TRI graphs an edge switch gives level-1 and an edge swap level-2 interlacing.~\cite{Aizenman2017APPA} In tetrahedral networks the switch gave only $|\Delta N|\le1$ with and without a circulator, so the interlacing level does not distinguish the classes [Figs.~3 and~7 of Ref.~\onlinecite{Yunko2020PRE}]; the swap gave $|\Delta N|\le2$, with $|\Delta N|=2$ reached in both cases, but the regions with $|\Delta N|=2$ were rarer and narrower with the circulator: with $\delta$ the width of such a region and $\Delta=\SI{67}{MHz}$ the mean level spacing, the average width was $\avg{\delta}/\Delta=0.07\pm0.02$ against $0.20\pm0.04$ without it [Figs.~2 and~4 and p.~6 of Ref.~\onlinecite{Bialous2024PRE}].

\subsection{Topological invariants}\label{sec:euler}
\begin{figure}[!htbp]
	\centering
	\includegraphics[width=0.6\linewidth]{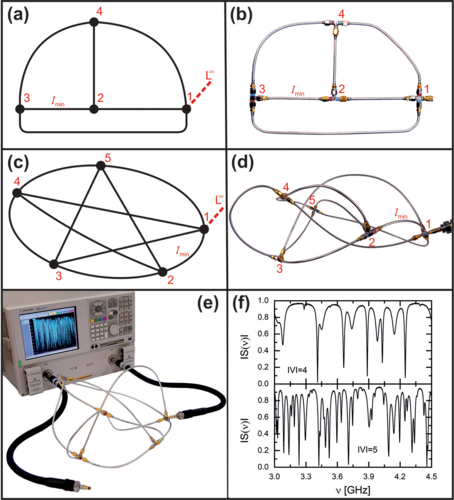}
	\caption{Complete graphs and networks used to hear $\chi$. (a) Scheme of the planar graph $K_4$ ($|V|=4$, $|E|=6$) and (b) the microwave network with the same topology; (c) scheme of the nonplanar graph $K_5$ ($|V|=5$, $|E|=10$) and (d) its network. The lead is drawn as a red dotted line. (e) A network connected to the vector network analyzer by a flexible microwave cable, which acts as an infinite lead. (f) Moduli of the measured reflection $|S(\nu)|$ of the $K_4$ and $K_5$ networks between 3.0 and 4.5~GHz. Reprinted figure with permission from M.~{\L}awniczak, P.~Kurasov, S.~Bauch, M.~Bia{\l}ous, V.~Yunko, L.~Sirko, Phys. Rev. E \textbf{101}, 052320 (2020).\cite{Lawniczak2020PREa} Copyright (2020) by the American Physical Society.}
	\label{fig:fig11}
\end{figure}

\begin{figure}[!htbp]
	\centering
	\includegraphics[width=0.9\linewidth]{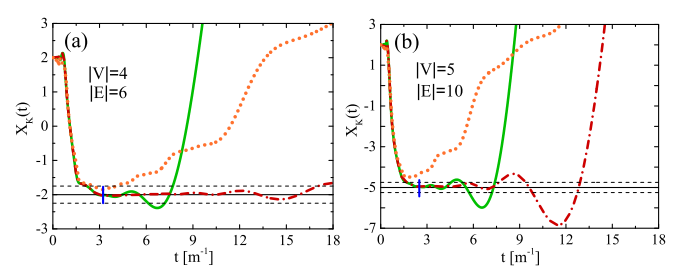}
	\caption{$X_K(t)$ from the measured resonances of (a) $K_4$ and (b) $K_5$, with the minimal and with all measured resonances; plateaus at $\chi=-2$ and $-5$. The slowly converging series is shown for comparison. Reprinted figure with permission from M.~{\L}awniczak, P.~Kurasov, S.~Bauch, M.~Bia{\l}ous, V.~Yunko, L.~Sirko, Phys. Rev. E \textbf{101}, 052320 (2020).~\cite{Lawniczak2020PREa} Copyright (2020) by the American Physical Society.}
	\label{fig:fig12}
\end{figure}

The Euler characteristic $\chi=|V|-|E|$ fixes the number of independent cycles, $\beta_1=1-\chi$.~\cite{Lawniczak2020PREa} For a connected graph with standard vertex conditions, Kurasov proved that the spectrum of the closed graph determines $\chi$: in the trace formula, test functions supported on lengths shorter than the shortest periodic orbit remove the periodic-orbit sum; in the series below, the sums run over the nonzero $k_n$, with $k_n^2$ the eigenvalues counted with multiplicity. With a step function he obtained $\chi=2+\lim_{t\to\infty}\sum_{k_n\neq0}(2t/k_n)\sin(k_n/t)[2\cos(k_n/t)-1]$ [Theorem~3, Eq.~(4.1) of Ref.~\onlinecite{Kurasov2008ArkMat}],
\begin{equation}
	\chi=X(t)\big|_{t\ge t_0},\quad X(t)=2+2\sum_{k_n\neq0}\cos\!\left(\frac{k_n}{2t}\right)\left[\frac{\sin(k_n/4t)}{k_n/4t}\right]^2,\quad t_0=\frac{1}{2l_{\min}},
	\label{eq:euler-kurasov}
\end{equation}
with $l_{\min}$ the shortest edge and $2l_{\min}$ the shortest periodic orbit of a simple graph [Eqs.~(3) and~(A6) of Ref.~\onlinecite{Lawniczak2020PREa}]. Because these series converge slowly, {\L}awniczak \textit{et al.}\ derived in Sec.~II of their paper a new series with the smoother test function $1-\cos(2\pi x)$ on $[0,1]$ [Eqs.~(4), (A2)--(A8) of Ref.~\onlinecite{Lawniczak2020PREa}],
\begin{equation}
	\chi=X(t)\big|_{t\ge t_0},\qquad X(t)=2+8\pi^2\sum_{k_n\neq0}\frac{\sin(k_n/t)}{(k_n/t)\left[(2\pi)^2-(k_n/t)^2\right]} .
	\label{eq:euler-fast}
\end{equation}
The terms decay as $k_n^{-1}$, $k_n^{-2}$ and $k_n^{-3}$ in the three series. For an error below $\epsilon$ at $t_0$ the truncated sum needs $2\Ltot t_0\{1-\exp[-\epsilon\pi/(\Ltot t_0)]\}^{-1/2}+|V|-1$ eigenvalues with Eq.~\eqref{eq:euler-fast} but about $32(\Ltot t_0)^2/(\epsilon\pi^2)+|V|-1$ with Eq.~\eqref{eq:euler-kurasov}; for $\epsilon=1/4$ this gave 28 and 74 resonances for the complete graphs $K_4$ and $K_5$, against about 1243 with the original series for $K_5$ [Eqs.~(6), (A11)--(A16) of Ref.~\onlinecite{Lawniczak2020PREa}]. The networks were measured in reflection through one flexible cable, which acts as an infinite lead, and 106 resonances were identified between 0.31 and 10.76~GHz for $K_4$ (Fig.~\ref{fig:fig11}).\cite{Lawniczak2020PREa} With the measured resonance frequencies of the open networks in place of the eigenvalues of the closed graph (Sec.~\ref{sec:qg}), the fast series gave plateaus at $\chi=-2$ and $-5$, whereas the original series converged much worse and, for $K_5$, stayed far from $\chi$ (Fig.~\ref{fig:fig12}).~\cite{Lawniczak2020PREa} With Dirichlet conditions at $|V_D|$ pendant vertices the series returns $\chi_G=\chi-|V_D|$, which measurements confirmed for several networks [Fig.~2 of Ref.~\onlinecite{Lawniczak2021SRb}]. The Dirichlet vertices were identified by a direct-current test: a network with standard conditions only has the eigenvalue $\lambda_0=0$ and zero electric conductance, whereas a single Dirichlet vertex, at which the inner and outer conductors are soldered together, makes the conductance infinite [Sec.~5 of Ref.~\onlinecite{Farooq2022Math}].~\cite{Lawniczak2021SRb} Moreover, for graphs split at common vertices, edges, or simultaneously at vertices and edges, the resulting parts recover the number of common
vertices and/or cut edges.~\cite{Farooq2023PS,Farooq2022Entropy,Farooq2022Math} The summand of Eq.~\eqref{eq:euler-fast} tends to 2 for $k_n\ll t$, so each resonance missed at low frequency lowers $X(t)$ by about 2 and moves the plateau to a wrong value, whereas resonances missed beyond $N\approx100$--150 affect Eq.~\eqref{eq:euler-fast} very weakly.~\cite{Lawniczak2020PREa} 

\subsection{Isospectral and isoscattering graphs}\label{sec:isoscattering}
\begin{figure}[!htbp]
	\centering
	\includegraphics[width=0.6\linewidth]{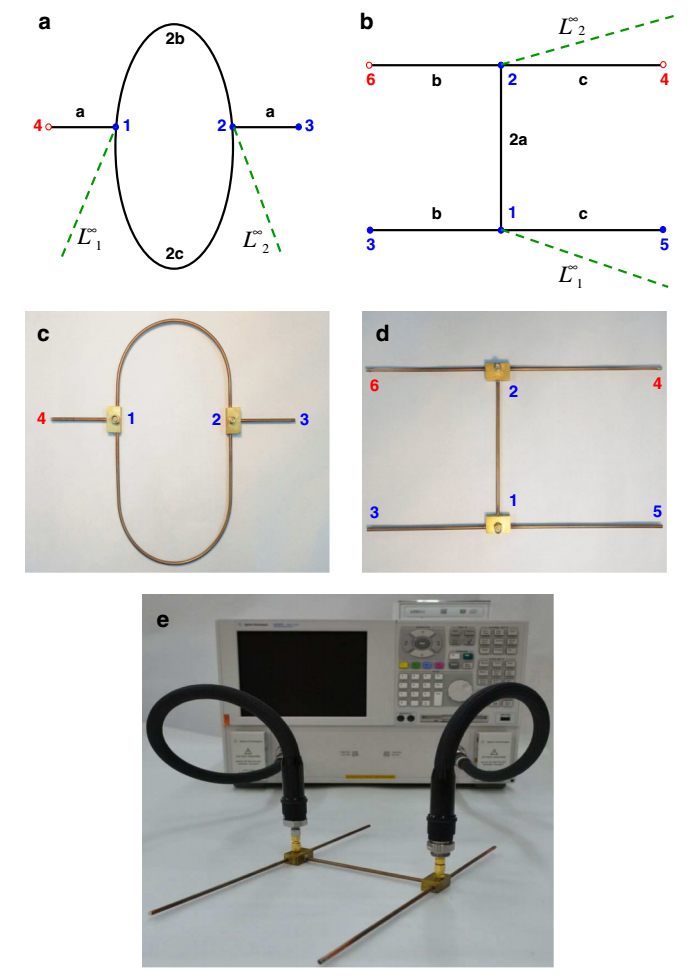}
	\caption{The isoscattering pair: schemes of the two graphs with Neumann and Dirichlet vertices and two leads, photographs of the networks, and the setup. Reprinted figure with permission from O.~Hul, M.~{\L}awniczak, S.~Bauch, A.~Sawicki, M.~Ku\'s, L.~Sirko, Phys. Rev. Lett. \textbf{109}, 040402 (2012).~\cite{Hul2012PRL} Copyright (2012) by the American Physical Society.}
	\label{fig:fig13}
\end{figure}

Two graphs are isoscattering when their scattering matrices are related by a frequency-independent transplantation matrix $T$, $\Smat^{(\mathrm{II})}=T^{-1}\Smat^{(\mathrm{I})}T$, which implies equal determinants, poles and traces [Eq.~(3) of Ref.~\onlinecite{Hul2012PRL}]. Hul \textit{et al.}\ made an isospectral pair of graphs isoscattering by attaching two leads in a way that preserves the symmetry of the construction,\cite{Band2010JPA} and built both graphs as networks [Fig.~\ref{fig:fig13}; Fig.~1 of Ref.~\onlinecite{Hul2012PRL}]. The phases of the two determinants agreed very well from \SIrange{0.01}{1.7}{GHz}, and transplanting the measured $\Smat$ of one network reproduced the elements of the other [Figs.~1--3 of Ref.~\onlinecite{Hul2012PRL}]. Up to \SI{3}{GHz} the measured resonances lay at the computed poles, with a mean ratio of measured to computed widths of $0.99\pm0.13$, and the networks were isopolar and isophasal within the errors [Fig.~2 of Ref.~\onlinecite{Lawniczak2014PRE}]. The construction extends to isoscattering strings of any length, confirmed for two units with four leads by comparing the traces of the scattering matrices, which need only their diagonal elements [Eq.~(13), Figs.~3--4 of Ref.~\onlinecite{Lawniczak2021SRa}]. Equal determinants, poles or traces are necessary consequences of transplantation but not sufficient tests of it; only the reconstruction of matrix elements tests the relation itself.

\begin{figure}[!htbp]
	\centering
	\includegraphics[width=0.85\linewidth]{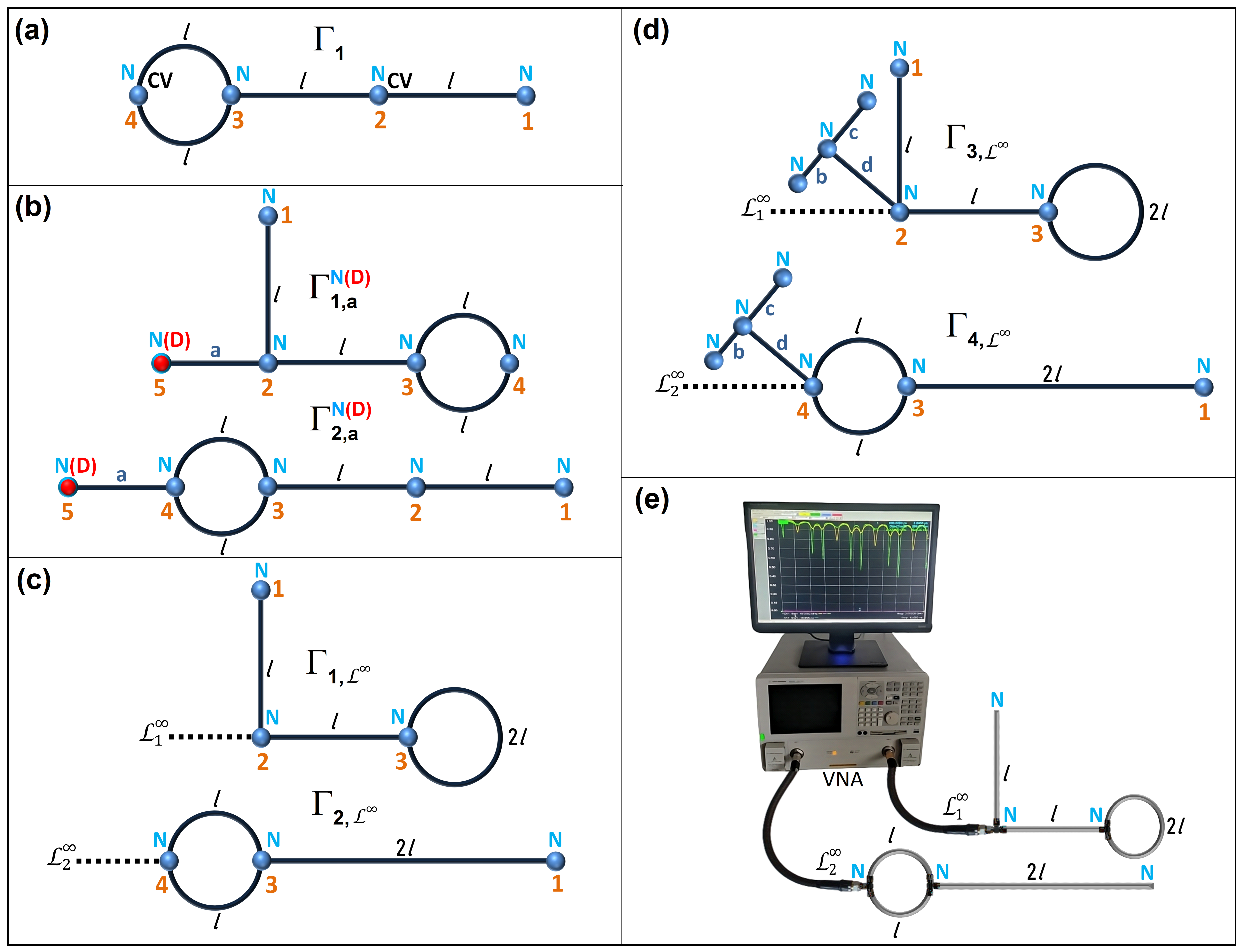}
	\caption{(a) Germ graph $\Gamma_1$ with standard (Neumann, N) conditions and two contact vertices, $v_2$ and $v_4$ (CV), whose $M$-functions are equal. (b) Two pairs of isospectral graphs, obtained by attaching at $v_2$ or at $v_4$ an edge of length $a$ with a Neumann or a Dirichlet (D) end. (c) Isoscattering networks $\Gamma_{1,\mathcal{L}^\infty}$ and $\Gamma_{2,\mathcal{L}^\infty}$: the germ graph with the lead (dotted line) at $v_2$ or at $v_4$. (d) Isoscattering networks $\Gamma_{3,\mathcal{L}^\infty}$ and $\Gamma_{4,\mathcal{L}^\infty}$, obtained by connecting a three-edge star graph to the contact vertices. (e) The networks $\Gamma_{1,\mathcal{L}^\infty}$ and $\Gamma_{2,\mathcal{L}^\infty}$, of total length $4l=\SI{1.1580\pm0.0012}{m}$, connected to the vector network analyzer. Reproduced from P.~Kurasov, O.~Farooq, M.~{\L}awniczak, S.~Bauch, M.-E.~Pistol, M.~de~Courcy-Ireland, L.~Sirko, Phys. Rev. Research \textbf{7}, L022071 (2025),\cite{Kurasov2025PRR} under a Creative Commons Attribution 4.0 International License (CC BY 4.0).}
	\label{fig:fig14}
\end{figure}

\begin{figure}[!htbp]
	\centering
	\includegraphics[width=1\linewidth]{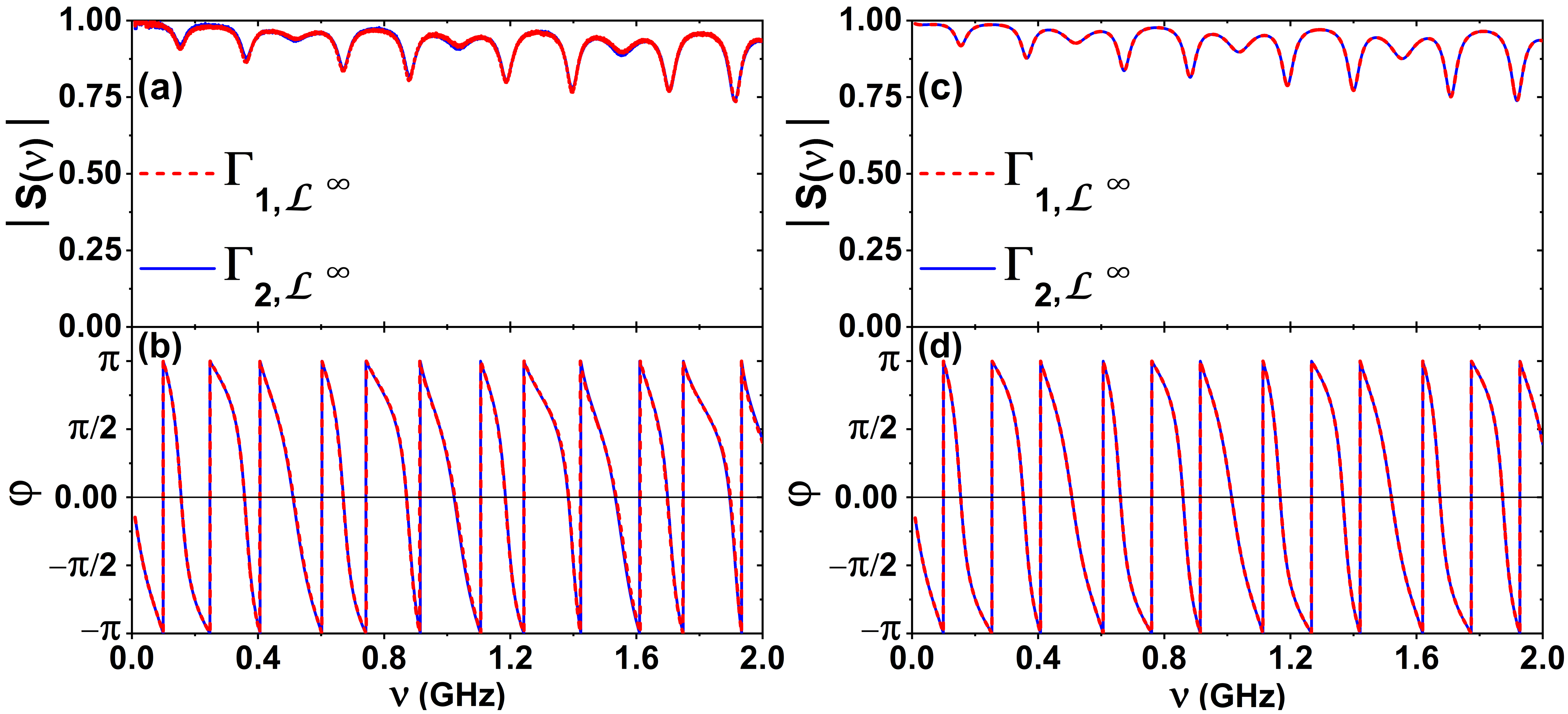}
	\caption{One-port scattering matrices of the isoscattering networks $\Gamma_{1,\mathcal{L}^\infty}$ (red broken lines) and $\Gamma_{2,\mathcal{L}^\infty}$ (blue solid lines) between 0.01 and 2~GHz: measured amplitude $|S(\nu)|$ (a) and phase $\varphi$ (b), and the same calculated with dissipative $M$-functions, $k\to k+\ii\cableloss\sqrt{k}$ with $\cableloss=\SI{0.0055}{m^{-1/2}}$ (c, d). The curves of the two networks overlap in each panel. Reproduced from P.~Kurasov, O.~Farooq, M.~{\L}awniczak, S.~Bauch, M.-E.~Pistol, M.~de~Courcy-Ireland, L.~Sirko, Phys. Rev. Research \textbf{7}, L022071 (2025),\cite{Kurasov2025PRR} under a Creative Commons Attribution 4.0 International License (CC BY 4.0).}
	\label{fig:fig15}
\end{figure}

The Titchmarsh--Weyl $M$-function maps the values at the contact vertices of a solution of the eigenvalue equation to the sums of its normal derivatives there. It determines the scattering matrix of the graph with leads attached at these vertices, $\Smat_\Gamma=(\ii k\hat I-M_\Gamma)(\ii k\hat I+M_\Gamma)^{-1}$, and is related to the Wigner reaction matrix by $M=-k\Kmat$ in the conventions of [Ref.~\onlinecite{Kurasov2025PRR} Eqs.~(1) and~(3) and p.~2 there].\cite{Kurasov2024book} Since the $M$-function of graphs glued at their contact vertices is the sum of their $M$-functions [Eq.~(2) of Ref.~\onlinecite{Kurasov2025PRR}], Kurasov \textit{et al.}\ started from a germ graph whose two contact vertices have equal $M$-functions and obtained families of isoscattering graphs by attaching any graph at either vertex (Theorem~1 and Fig.~\ref{fig:fig14}(a)--(b)). Such graphs are also isospectral when their invisible spectra, of eigenfunctions that satisfy both Dirichlet and standard conditions at the contact vertices, coincide. Two measured pairs of networks, the germ graph with the lead at either contact vertex and the germ graph with a three-edge star graph attached, had equal one-element scattering matrices, in agreement also with calculations with absorption [Fig.~\ref{fig:fig14}(c)--(e), Fig.~\ref{fig:fig15}; Figs.~1--3 of Ref.~\onlinecite{Kurasov2025PRR}]. Table~\ref{tab:isoscattering} compares this notion with transplantation.

\begin{table}[!tb]
	\caption{The two notions of isoscattering used in the reviewed papers.}
	\label{tab:isoscattering}
	\newcommand*{\tcA}[1]{\tabcell{0.15\linewidth}{#1}}%
	\newcommand*{\tcB}[1]{\tabcell{0.39\linewidth}{#1}}%
	\newcommand*{\tcC}[1]{\tabcell{0.39\linewidth}{#1}}%
	\begin{ruledtabular}
		\begin{tabular}{lll}
			& Equal determinant of scattering matrices & Equal scattering matrices\\
			\hline
			\tcA{Definition} & \tcB{$\Smat^{(\mathrm{II})}(k)=T^{-1}\Smat^{(\mathrm{I})}(k)T$, with $T$ independent of $k$ [Eq.~(3) of Ref.~\onlinecite{Hul2012PRL}]} & \tcC{$\Smat^{(\mathrm{II})}(k)=\Smat^{(\mathrm{I})}(k)$, implied by equal M-functions~\cite{Kurasov2025PRR}}\\
			\tcA{Closed graphs (reviewed constructions)} & \tcB{isospectral by construction~\cite{Band2010JPA}} & \tcC{isospectral only if the invisible spectra coincide~\cite{Kurasov2025PRR}}\\
			\tcA{Tests} & \tcB{necessary: phases of $\det\Smat$, poles, $\mathrm{tr}\,\Smat$; direct: transplanted matrix elements} & \tcC{direct comparison of the measured $\Smat$}\\
			\tcA{Papers} & \tcB{Refs.~\onlinecite{Hul2012PRL,Lawniczak2014PRE,Lawniczak2021SRa}} & \tcC{Refs.~\onlinecite{Farooq2025SR,Kurasov2025PRR}; with one contact vertex the two notions coincide~\cite{Farooq2025SR}}\\
		\end{tabular}
	\end{ruledtabular}
\end{table}

\subsection{What at contact vertices cannot hear?}\label{sec:invisible}
For standard vertex conditions, an eigenfunction that vanishes at a contact vertex and whose derivatives sum to zero there does not contribute to the M-function, therefore is not visible in measured spectrum.~\cite{Farooq2025SR} Farooq \textit{et al.}\ built two graphs of different topology with identical M-functions, one of which has two such invisible eigenvalues; between \SIlist{0.01;1}{GHz} their measured $S$ agreed almost perfectly, so that without prior knowledge one might conclude that the graphs are isospectral, and a small perturbation made the hidden states visible as resonances [Figs.~1, 4--5 of Ref.~\onlinecite{Farooq2025SR}]. These results show that what a measurement can hear depends on where the leads are attached, the theme of Secs.~\ref{sec:open} and~\ref{sec:devices}.

\section{Resonances of open graphs}\label{sec:open}
In open graphs the coupling to the leads is part of the system: where the leads are attached decides how many resonances there are (Sec.~\ref{sec:nonweyl}), which eigenstates can be seen (Sec.~\ref{sec:invisible}) and how fast embedded states decay (Sec.~\ref{sec:topres}).

\subsection{Topological resonances}\label{sec:topres}
With commensurate lengths a graph can have eigenfunctions that vanish at the vertices of a cycle and do not reach the leads; detuning the lengths turns these embedded eigenvalues into topological resonances,~\cite{Gnutzmann2013PRL} whose widths obey a Fermi golden rule.~\cite{Lee2016JMP} The edge lengths were detuned with a dimensionless parameter $t$, e.g.\ $l_3=l_0(1-t)$ and $l_4=l_0$ for a two-edge network [Sec.~IV~A of Ref.~\onlinecite{Lawniczak2021PRE}], so that in a fit of $\mathrm{Im}\,k=at^2+b$ both $a$ and $b$ have the units of $k$. For the two-edge network the fit to the measured trajectory gave $a=-2.11\pm\SI{0.40}{m^{-1}}$ against the predicted \SI{-2.45}{m^{-1}}, and for a five-edge network $a=-0.46\pm\SI{0.03}{m^{-1}}$ against \SI{-0.46}{m^{-1}}, the offset $b$ accounting for absorption [Figs.~3--4 of Ref.~\onlinecite{Lawniczak2021PRE}].

\subsection{Non-Weyl resonance counting}\label{sec:nonweyl}
\begin{figure}[!htbp]
	\centering
	\includegraphics[width=0.8\linewidth]{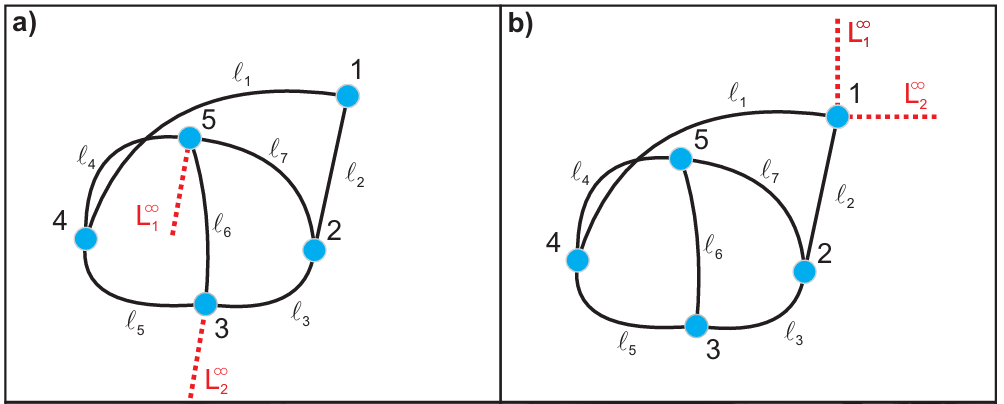}
	\caption{Schemes of (a) a Weyl graph and (b) a non-Weyl graph with the same seven edges, of total length $\Ltot=\sum_{i=1}^{7}l_i$. In (a) the two infinite leads $L_1^\infty$ and $L_2^\infty$ (red broken lines) are attached at two unbalanced vertices; in (b) both leads are attached at vertex~1, which is balanced, with two internal edges and two leads. The shortest edge leaving vertex~1, $l_s=l_2$, sets the effective size $\Ltot'=\Ltot-l_s$ of the non-Weyl graph. Adapted figure with permission from M.~{\L}awniczak, J.~Lipovsk{\'y}, L.~Sirko, Phys. Rev. Lett. \textbf{122}, 140503 (2019).\cite{Lawniczak2019PRL} Copyright (2019) by the American Physical Society.}
	\label{fig:fig16}
\end{figure}

\begin{figure}[!htbp]
	\centering
	\includegraphics[width=0.5\linewidth]{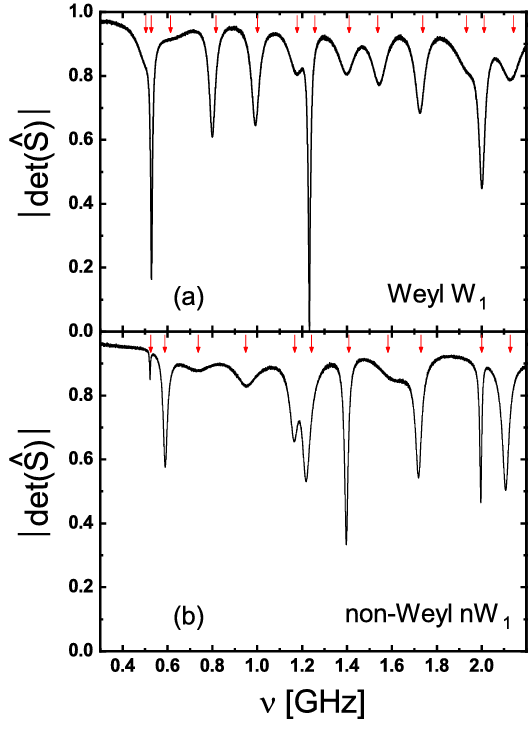}
	\caption{Modulus of the determinant of the measured scattering matrix, $|\det\Smat(\nu)|$, between 0.3 and 2.2~GHz for (a) the Weyl network W$_1$, with two unbalanced vertices, and (b) the non-Weyl network NW$_1$, with one balanced vertex; both have $\Ltot=\SI{0.999}{m}$, and $l_s=l_2=\SI{0.103}{m}$ gives $\Ltot'=\SI{0.896}{m}$ for NW$_1$. Red arrows mark the resonance positions computed with pseudo-orbits; (a) shows 13 resonances and (b) 11, as Weyl's law with $\Ltot$ and $\Ltot'$ predicts. Adapted figure with permission from M.~{\L}awniczak, J.~Lipovsk{\'y}, L.~Sirko, Phys. Rev. Lett. \textbf{122}, 140503 (2019).\cite{Lawniczak2019PRL} Copyright (2019) by the American Physical Society.}
	\label{fig:fig17}
\end{figure}

Davies and Pushnitski proved that the number of resonances of an open graph with standard coupling, counted in a half-disk of radius $R$ in the complex $k$ plane, grows with a smaller coefficient than in Weyl's law, $N(R)=\Ltot R/\pi+\mathcal{O}(1)$, if and only if the graph has a balanced vertex, at which the numbers of leads and internal edges are equal.\cite{Davies2011APDE,Lawniczak2019PRL} For edges of different lengths and a single balanced vertex, $\Ltot$ is replaced by the effective size $\Ltot'=\Ltot-l_s$, with $l_s$ the shortest edge leaving that vertex [Eqs.~(1) and~(2) of Ref.~\onlinecite{Lawniczak2019PRL}]. {\L}awniczak, Lipovsk\'y and Sirko tested this with two pairs of networks that share their internal edges and differ only in where the two leads are attached, at two unbalanced vertices or both at one balanced vertex [Fig.~\ref{fig:fig16}; Fig.~1 of Ref.~\onlinecite{Lawniczak2019PRL}]. 
Between \SIlist{0.3;2.2}{GHz} the Weyl and non-Weyl networks showed 13 and 11 resonances in the first pair and 15 and 12 in the second, as expected from $\Ltot$ and $\Ltot'$, at positions that agreed very well with pseudo-orbit calculations [Fig.~\ref{fig:fig17} for the first pair; Fig.~2 and Table~I of Ref.~\onlinecite{Lawniczak2019PRL}]; computed counts were later extended to \SI{2.8}{GHz} [Table~2 of Ref.~\onlinecite{Lawniczak2020Springer}]. The paper also shows why the size is reduced [Eqs.~(3)--(7) of Ref.~\onlinecite{Lawniczak2019PRL}]: with a fictitious vertex of degree two placed on the second internal edge at the distance $l_s$ from the balanced vertex, the symmetric combinations of the amplitudes on the two internal edges and on the two leads obey the standard condition of a vertex of degree two, which transmits without reflection, and the antisymmetric combinations a Dirichlet condition, so that the edge of length $l_s$ becomes part of a lead. We read the general mechanism as impedance matching: for equal amplitudes on the $n_{\mathrm e}$ internal edges, the internal block of the Neumann vertex matrix has the eigenvalue $(n_{\mathrm e}-n_{\ell})/(n_{\mathrm e}+n_{\ell})$, with $n_\ell$ leads, which vanishes at a balanced vertex, so this wave leaves through the leads without reflection. The test is also demanding: the expected losses, $l_s\Delta k/\pi$, are only 1.3 and 2.3 resonances for $l_s=0.103$ and \SI{0.179}{m} [Table~I of Ref.~\onlinecite{Lawniczak2019PRL}], with which the observed reductions, 2 and 3, are consistent within the $\mathcal{O}(1)$ terms; and the resonances were counted as dips of $|\det\Smat|$ (Fig.~\ref{fig:fig17}), which exist only through absorption, since $|\det\Smat|=1$ without losses, and are shallow for broad resonances. The agreement of the positions with the computed poles is therefore the stronger evidence. Lu \textit{et al.}\ observed the mechanism in the complex plane: at a balanced coupling vertex resonances moved to large widths in a superradiant transition.\cite{Lu2024arXiv}
\section{Graph-based devices}\label{sec:devices}

\subsection{Narrow-band filters}
\begin{figure}[!htbp]
	\centering
	\includegraphics[width=0.9\linewidth]{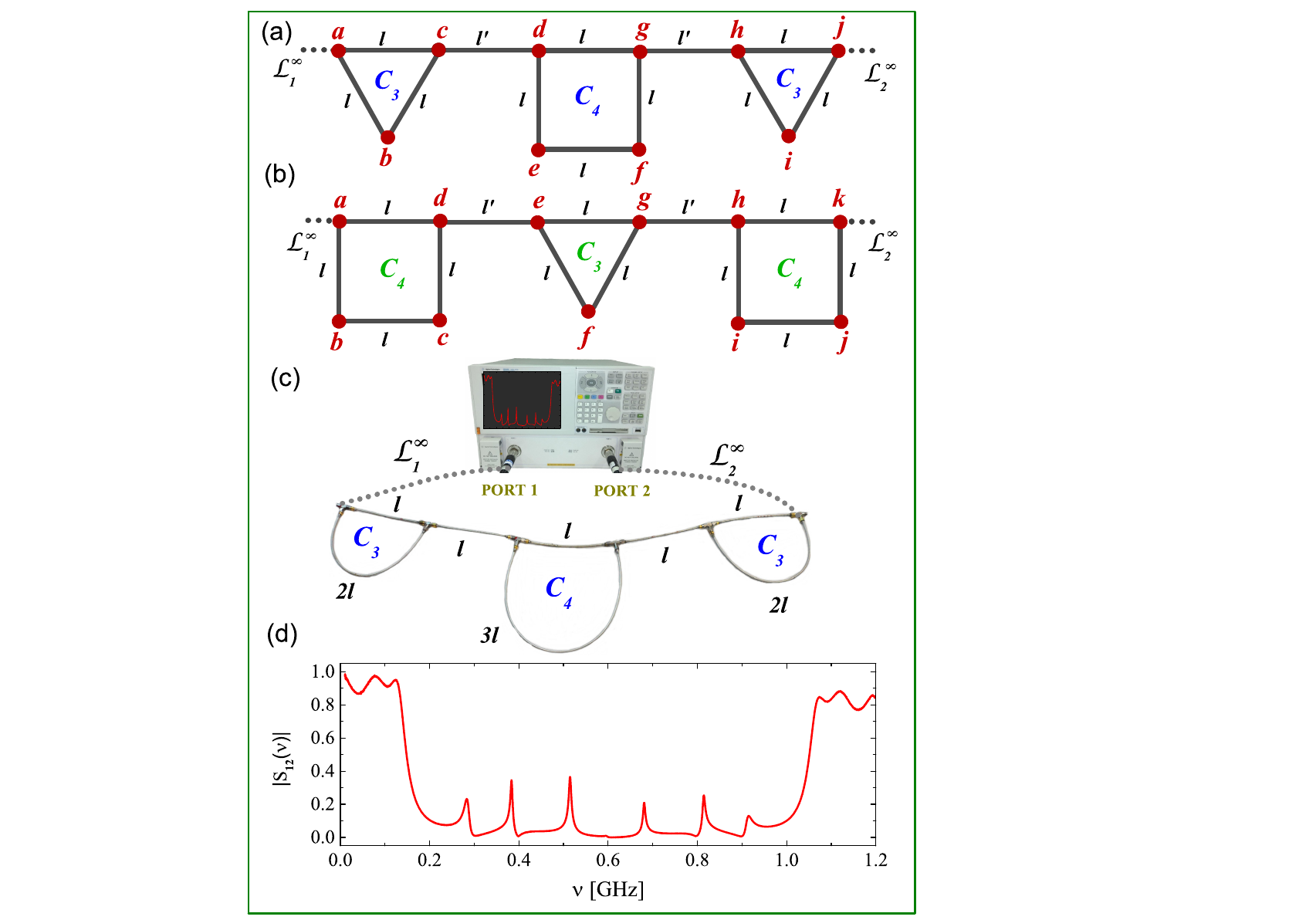}
	\caption{(a) Triangle--square--triangle graph $C_3C_4C_3$ and (b) square--triangle--square graph $C_4C_3C_4$, built from regular polygons with edges of optical length $l$ joined by edges of length $l'$, with vertices of degree three and two; the leads $\mathcal{L}_1^\infty$ and $\mathcal{L}_2^\infty$ are attached at the outer vertices of the end polygons. (c) The $C_3C_4C_3$ network connected to ports 1 and 2 of the vector network analyzer; the polygon edges joined through vertices of degree two are single cables of length $2l$ (triangles) and $3l$ (square). (d) Measured transmission amplitude $|S_{12}(\nu)|$ of this network between 0 and 1.2~GHz. Reprinted figure with permission from A.~Akhshani, M.~Bia{\l}ous, L.~Sirko, Phys. Rev. E \textbf{108}, 034219 (2023).\cite{Akhshani2023PRE} Copyright (2023) by the American Physical Society.}
	\label{fig:fig18}
\end{figure}

\begin{figure}[!htbp]
	\centering
	\includegraphics[width=0.6\linewidth]{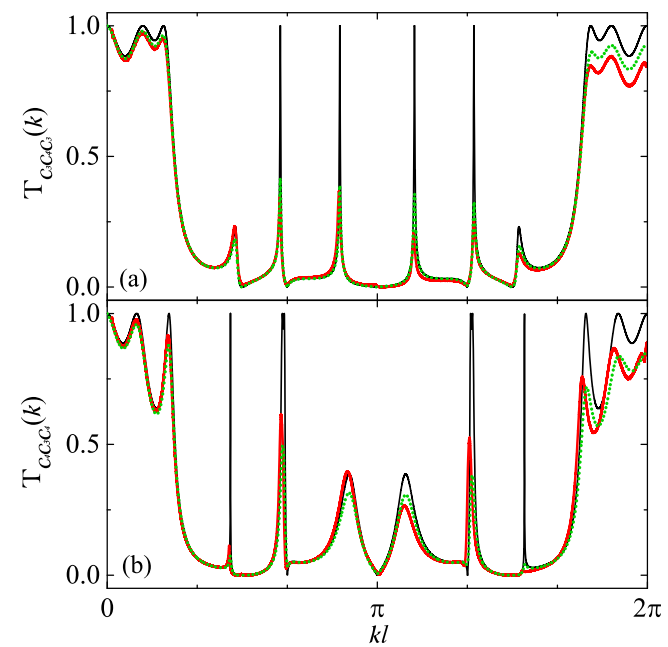}
	\caption{Transmission amplitude versus $kl$ for $l'=l$: (a) $C_3C_4C_3$ and (b) $C_4C_3C_4$. Lossless graphs (black solid), graphs with absorption $\cableloss=\SI{0.009}{m^{-1/2}}$ (green dotted) and measured networks (red solid). Reprinted figure with permission from A.~Akhshani, M.~Bia{\l}ous, L.~Sirko, Phys. Rev. E \textbf{108}, 034219 (2023).\cite{Akhshani2023PRE} Copyright (2023) by the American Physical Society.}
	\label{fig:fig19}
\end{figure}

Akhshani \textit{et al.} studied two graphs built from regular polygons with edges $l$, a triangle--square--triangle graph $C_3C_4C_3$ and a square--triangle--square graph $C_4C_3C_4$, …with the polygons joined by edges $l'$ [Fig.~\ref{fig:fig18}(a)--(b); Fig.~1 of Ref.~\onlinecite{Akhshani2023PRE}]. 
In the measured $C_3C_4C_3$ network, with $l'=l=\SI{0.25}{m}$ (optical length), the polygon edges joined through vertices of degree two were realized as single cables of length $2l$ and $3l$, and the transmission amplitude $|S_{12}(\nu)|$ was measured between the two outer vertices (Fig.~\ref{fig:fig18}(c)--(d)). For $l'=l$ the transmission of the lossless graph shows bands of suppressed transmission with narrow peaks of full transmission, symmetric about $kl=\pi$; the measured networks agreed with calculations that include absorption, which lowers the peaks and breaks the symmetry [Fig.~\ref{fig:fig19}(a) and (b); Fig.~2 of Ref.~\onlinecite{Akhshani2023PRE}]. 
For the rationally related choice $l'=l/3$ the suppression bands with narrow peaks persist and the symmetry axis moves to $kl=3\pi$, i.e.\ $kl'=\pi$ (Fig.~3); for the incommensurate choice $l'=l/\pi$ no repetition or symmetry axis is visible for $0\le kl\le6\pi$, although suppression bands with narrow peaks remain [Fig.~4 of Ref.~\onlinecite{Akhshani2023PRE}]. The authors propose such graphs as ultranarrow band-pass filters.~\cite{Akhshani2023PRE} This suggests a design rule: when all lengths are integer multiples of a common length $l_0$, the transmission amplitude of the lossless graph with real vertex scattering matrices is a rational function of $z=\ee^{\ii kl_0}$ with real coefficients, so $|t|$ is periodic in $kl_0$ with period $2\pi$ and symmetric about $kl_0=\pi$; here $l_0=l$ for $l'=l$ and $l_0=l/3$ for $l'=l/3$, whereas incommensurate lengths admit no such axis.

\subsection{A discrete $k$-space angular filter}
\begin{figure}[!hbp]
	\centering
	 \includegraphics[width=0.6\linewidth]{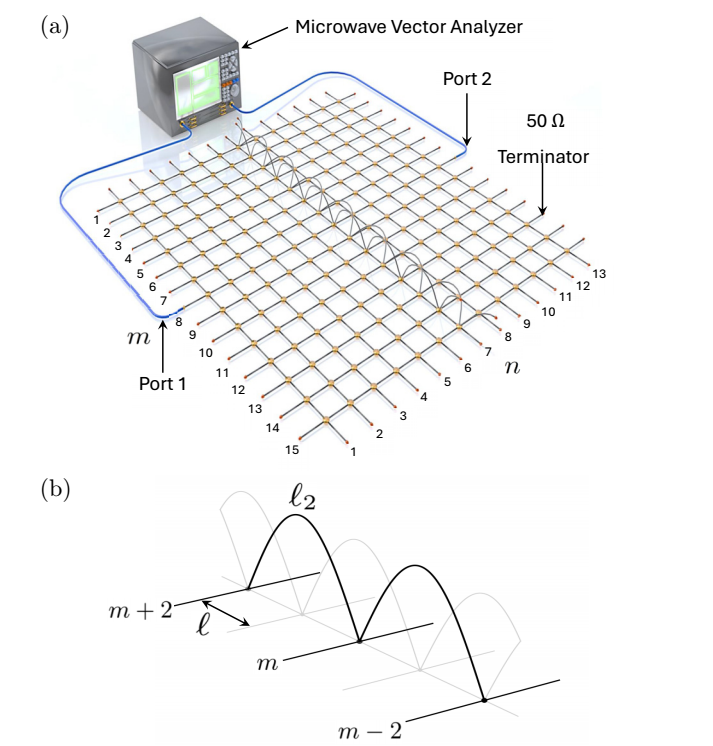}
	\caption{(a) The lattice network of $13\times15$ vertices joined by coaxial cables of length $\ell$: port~1 of the vector network analyzer feeds a boundary vertex, port~2 records the output, and the other boundary leads end in \SI{50}{\ohm} terminators. (b) The filter: vertices on one line are joined to their second neighbors $(n,m\pm2)$ by resonant bonds of length $\ell_2$. Reprinted figures with permission from M.~{\L}awniczak, T.~M.~Lawrie, S.~Bauch, G.~Tanner, L.~Sirko, Phys. Rev. Applied \textbf{25}, 064043 (2026).\cite{Lawniczak2026PRApplied} Copyright (2026) by the American Physical Society.}
	\label{fig:fig20}
\end{figure}

\begin{figure}[!htbp]
	\centering
	\includegraphics[width=0.9\linewidth]{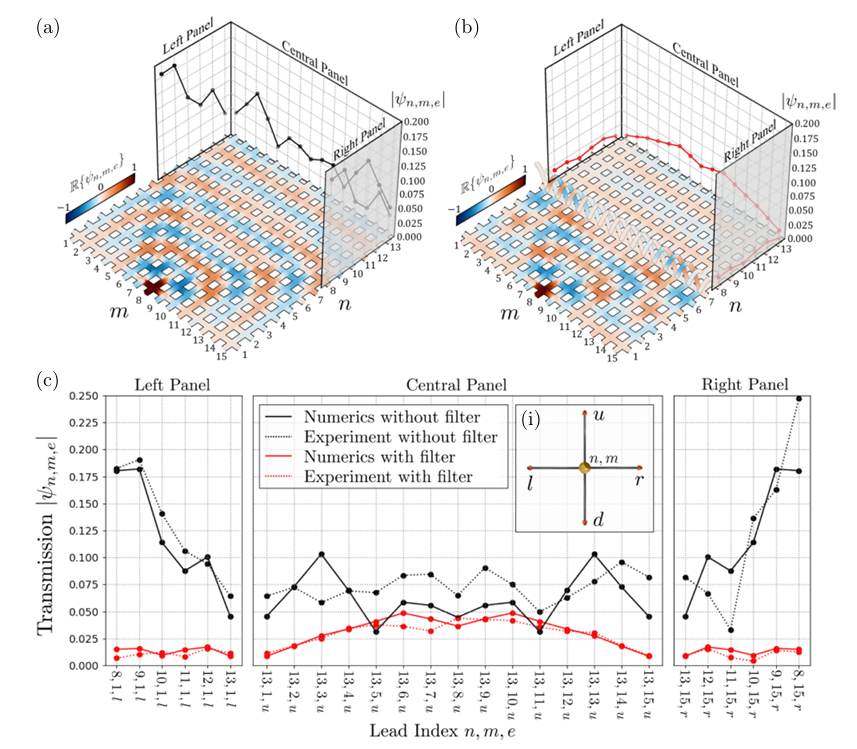}
	\caption{Computed real part of the wave function, $\mathrm{Re}\,\psi_{n,m,e}$, on the bonds of the $13\times15$ lattice at $f=\SI{203.70}{MHz}$ for a unit excitation on the lead $(1,8,d)$, (a) without and (b) with the filter at $n=7$; the transmission to the output leads on the far side is plotted in the left, central and right panels. (c) Transmission to the individual output leads, labeled by vertex $(n,m)$ and direction $e$: numerics (solid lines) and experiment (dotted lines), without (black) and with (red) the filter. Without the filter the wave reaches mainly the lateral leads; with it the transmission is suppressed except near the center. Inset (i): lead directions $l$, $r$, $d$ and $u$ at a vertex. Reprinted figure with permission from M.~{\L}awniczak, T.~M.~Lawrie, S.~Bauch, G.~Tanner, L.~Sirko, Phys. Rev. Applied \textbf{25}, 064043 (2026).\cite{Lawniczak2026PRApplied} Copyright (2026) by the American Physical Society.}
	\label{fig:fig21}
\end{figure}

A $13\times15$ lattice with a line of resonant second-neighbor bonds (filter bonds) worked as a discrete $k$-space angular filter (Fig.~\ref{fig:fig20}(a)--(b)).\cite{Lawniczak2026PRApplied} The signal entered at a boundary vertex and was recorded via output leads on the opposite side, the other boundary vertices being terminated by \SI{50}{\ohm} loads. At $f=\SI{203.70}{MHz}$, where the filter bonds of optical length $l_2=\SI{147.46}{cm}$ satisfy the resonance condition $kl_2=q\pi$ with $q=2$ [Eq.~(18) of Ref.~\onlinecite{Lawniczak2026PRApplied}], the lattice without the filter, with bonds of optical length $l=\SI{32.85}{cm}$, transmitted mainly toward the lateral output vertices, at propagation angles of about $45^\circ$, and the filter strongly suppressed this lateral transmission while keeping a maximum at the central output vertices, i.e.\ at normal incidence; measured and simulated transmissions agreed closely [Fig.~\ref{fig:fig21}; Fig.~4 of Ref.~\onlinecite{Lawniczak2026PRApplied}].

\section{Summary}\label{sec:summary}

The spectral statistics of microwave networks are consistent with the three Dyson ensembles, $\dyson=1,2,4$, and with the GOE--GUE crossover, under the conditions specified in each experiment (Sec.~\ref{sec:spectral-synthesis}). The short-range statistics agree with the predictions for the class of each construction, except for the shifted NNSD of the coupled unidirectional network,~\cite{Farooq2024PRE} whereas the long-range statistics agree only over a few mean spacings: beyond, random-missing-level expressions describe several data sets phenomenologically, without identifying the loss mechanism, and computed complete spectra show non-universal short orbits of the specific graph. Numerical parametric studies point the same way, with deviations that grow with the size and vertex degree of Neumann graphs and are suppressed by COE vertex matrices.~\cite{Hul2009PRE,Hul2011PRE}

In absorbing networks, the single-channel distributions of reflection and reaction-matrix quantities agree with the absorption-dependent predictions in all three classes at the fitted $\absorb$, a test of their shapes at a fixed first moment (Sec.~\ref{sec:scattering}). Off-diagonal elements were tested in the GUE class,~\cite{Lawniczak2020PREb} where GSE results of another group deviate,~\cite{Che2025PRE} and the enhancement factor separates the measured GOE and GUE networks but does not alone certify the class.~\cite{Lawniczak2010PRE,Lawniczak2020PREb,Farooq2024PRE}

Isoscattering does not imply isospectrality. Within the construction from equal M-functions, eigenstates invisible from the leads are a demonstrated mechanism.~\cite{Farooq2025SR,Kurasov2025PRR} In contrast the transplantation pairs considered in the papers, ~\cite{Hul2012PRL,Lawniczak2014PRE} are both isospectral and isoscattering.

We demonstrated that the Euler characteristic series is a theorem that can also be applied to open graphs. When evaluated using finite sets of low-frequency resonances of the measured networks, plateaus were observed  at $\chi$, or at $\chi-|V_D|$ with $|V_D|$ Dirichlet vertices, (Sec.~\ref{sec:euler}).~\cite{Lawniczak2020PREa,Lawniczak2021SRb} 

The measured shifts after edge switches and swaps agree with the interlacing bounds, but the interlacing level does not distinguish TRI from circulator networks; only the frequency and width of the level-2 regions do this.~\cite{Yunko2020PRE,Bialous2024PRE} 

In open graphs leads coupling a network to the environment shape the resonances,~\cite{Lawniczak2019PRL,Lawniczak2021PRE} and geometry and commensurability shape the transmission of graph-based filters.~\cite{Akhshani2023PRE,Lawniczak2026PRApplied} In terms of the two programs of Sec.~\ref{sec:intro}, the statistical program has identified the regimes of random-matrix agreement and several causes of departure, namely missing levels, graph-specific periodic orbits and the back-scattering set by the vertex conditions; the deterministic program has turned selected theorems on graph spectra and scattering into experiments and exposed the limits set by the leads coupling a network to the environment, absorption, invisible states and non-unique inverse problems.

In conclusion, finite microwave graphs, with their deliberately  designed geometries and physical properties — including the presence or absence of symmetries, controlled absorption, and different vertex boundary conditions — provide a versatile platform for testing universal statistical predictions and investigating inverse problems in one-dimensional systems under well-controlled experimental conditions. Their primary strength lies in the ability to directly compare experimental measurements with theoretical calculations, enabling quantitative tests of theoretical predictions or straightforward interpretation of experimental results.

\section*{Author Declarations}
\subsection*{Acknowledgments}
M.B. acknowledges support from the National Science Centre, Poland, Grant No. 2024/53/B/ST2/00144.
\subsection*{Conflict of Interest}
The authors declare that they have no competing interests.
\subsection*{Author Contributions}
A.A. and L.S. wrote the manuscript. All authors reviewed the manuscript.
\section*{Data Availability Statement}
Data sharing is not applicable to this article as no new data were created or analyzed in this study.

\bibliography{review}

\end{document}